\documentclass{agujournal2019}
\usepackage{amsmath,amssymb,bm}
\usepackage{array}
\usepackage{booktabs}
\usepackage{pdflscape}
\usepackage{rotating}

\makeatletter
\AtBeginDocument{\def\Url@APACunderscore{\mbox{\texttt{\char95}}}}%
\makeatother

\makeatletter
\def\RV@rebuildWang\citeauthoryear#1#2#3{%
  \gdef\RV@jwresult{\citeauthoryear{Wang\ \BOthers {.}}{Wang\ \BOthers {.}}{#3}}%
}
\newcommand{\RVstripJWang}[1]{%
  \ifcsname b@#1\endcsname
    \expandafter\expandafter\expandafter\RV@rebuildWang\csname b@#1\endcsname
    \global\expandafter\let\csname b@#1\endcsname\RV@jwresult
  \fi
}
\AddToHook{begindocument/end}{%
  \RVstripJWang{Wang.Fu.2025}%
  \RVstripJWang{Wang.Menemenlis.2019}%
  \RVstripJWang{Wang.Flexas.2017}%
  \RVstripJWang{Wang.Stalin.2022}%
}
\makeatother

\draftfalse
\journalname{Earth and Space Science}

\makeatletter
\def\affiliation#1#2{\vskip-\parskip\relax{\centering{\footnotesize\baselineskip=10pt
$^{#1}$#2\par}}}
\makeatother
\begin{document}

\title{Regional Validation of the Surface Water and Ocean Topography Mission from a Global Community}
\authors{Jinbo Wang\affil{1},
Ananda Pascual\affil{2},
Martin Saraceno\affil{3,4,5},
Sebastiaan Swart\affil{6,7},
Louise Rousselet\affil{8},
Benoit Legresy\affil{9},
Magdalena Andres\affil{10},
Maxime Ballarotta\affil{11},
Tosca Ballerini\affil{12},
B\`arbara Barcel\'o-Llull\affil{2},
Paul D. Bates\affil{13},
Lisa M. Beal\affil{14},
Paul S. Bell\affil{15},
Arne Bendinger\affil{16,17},
Florence Birol\affil{18},
Pascal Bonnefond\affil{19},
Elisa Carli\affil{20},
Dihya Chaal\affil{21,22},
Xavier Chartrand\affil{23,24},
Alexandra Christensen\affil{26},
Solange Coadou-Chaventon\affil{6,27},
Sebasti\'an Cornejo-Guzm\'an\affil{3,4,5},
Sophie Cravatte\affil{18},
Fr\'ed\'eric Cyr\affil{25},
Mohammed Dabboor\affil{28},
Joseph M. D'Addezio\affil{29},
Andrea M. Doglioli\affil{30},
A. Nathanael Dossa\affil{14},
Francesco d'Ovidio\affil{17},
Franck Dumas\affil{31},
J. Thomas Farrar\affil{10},
Luciana Fenoglio\affil{32},
Nicholas P. Foukal\affil{21},
Lee-Lueng Fu\affil{26},
Pierre Garreau\affil{16},
Sarah T. Gille\affil{33},
Laura G\'omez-Navarro\affil{34},
G\'erald Gr\'egori\affil{30},
Bruce Haines\affil{26},
Guoqi Han\affil{35},
Andrea Hay\affil{36,9},
Allison Ho\affil{37},
Gregg Jacobs\affil{38},
Zhao Jing\affil{39,40,41},
Erika D. Johnson\affil{42},
Nicole L. Jones\affil{43},
Luke Kachelein\affil{26},
Sahra Kacimi\affil{26},
\'Elodie Kestenare\affil{18},
Yann Krien\affil{18},
Jos\'e Lagunas-Morales\affil{44},
Matthias Lankhorst\affil{33},
Luc Lenain\affil{33},
Leilou Levard\affil{18},
Guiomar L\'opez\affil{45},
Andrew J. Lucas\affil{33},
Pascal Matte\affil{23},
Volker Mohrholz\affil{46},
Baptiste Mourre\affil{2},
Michael Muglia\affil{47},
Simon Neill\affil{48},
Aur\'elien Luigi Serge Ponte\affil{16},
Bo Qiu\affil{37},
Luc Rainville\affil{49},
Matthew D. Rayson\affil{43},
Angelica R. Rodriguez\affil{50},
Laura Ruiz-Etcheverry\affil{3,4,5},
Ivan B. Savelyev\affil{42},
Harvey Seim\affil{51},
Uwe Send\affil{33},
Andrey Shcherbina\affil{49},
Marc Simard\affil{26},
Saulo M. Soares\affil{33},
Babette C. Tchonang\affil{52},
Andrew F. Thompson\affil{53},
Adrienne Tivy\affil{54},
Robert E. Todd\affil{10},
Yann-Treden Tranchant\affil{36},
Imen Turki\affil{55},
Cl\'ement Ubelmann\affil{56},
Diego Vega-Gimenez\affil{2},
Elisabet Verger-Miralles\affil{2},
Amy F. Waterhouse\affil{33},
Christopher Watson\affil{36},
W. Gordon Zhang\affil{10},
Zhiwei Zhang\affil{39}}
\affiliation{1}{Texas A\&M University, College Station, TX, USA}
\affiliation{2}{IMEDEA, CSIC-UIB, Spanish National Research Council, Spain}
\affiliation{3}{Universidad de Buenos Aires, Facultad de Ciencias Exactas y Naturales,\\ Departamento de Ciencias de la Atm\'osfera y los Oc\'eanos, Buenos Aires, Argentina}
\affiliation{4}{CONICET -- Universidad de Buenos Aires,\\ Centro de Investigaciones del Mar y la Atm\'osfera (CIMA), Buenos Aires, Argentina}
\affiliation{5}{CNRS -- IRD -- CONICET -- UBA,\\ Instituto Franco-Argentino para el Estudio del Clima y sus Impactos (IRL 3351 IFAECI),\\ Buenos Aires, Argentina}
\affiliation{6}{Department of Marine Sciences, University of Gothenburg, Gothenburg, Sweden}
\affiliation{7}{Department of Oceanography, University of Cape Town, Rondebosch, South Africa}
\affiliation{8}{Univ Toulouse, CNES, CNRS, IRD, LEGOS, Toulouse, France}
\affiliation{9}{CSIRO, Hobart, Australia}
\affiliation{10}{Woods Hole Oceanographic Institution, Woods Hole, MA, USA}
\affiliation{11}{Collecte Localisation Satellites (CLS), Ramonville-Saint-Agne, France}
\affiliation{12}{Thalassa -- Marine Research and Science Communication, Marseille, France}
\affiliation{13}{School of Geographical Sciences, University of Bristol, UK}
\affiliation{14}{Rosenstiel School of Marine, Atmospheric, and Earth Science,\\ University of Miami, Miami, FL, USA}
\affiliation{15}{National Oceanography Centre, Liverpool, UK}
\affiliation{16}{Univ Brest, Ifremer, CNRS, IRD, LOPS, F-29280 Plouzan\'e, France}
\affiliation{17}{Sorbonne Universit\'e, Laboratoire d'Oc\'eanographie et du Climat: Exp\'erimentations et Approches Num\'eriques (LOCEAN-IPSL),\\ CNRS, IRD, MNHN, Paris, France}
\affiliation{18}{Universit\'e de Toulouse, LEGOS (IRD, CNES, CNRS, UT3), Toulouse, France}
\affiliation{19}{LTE, Observatoire de Paris, Universit\'e PSL, CNRS, Sorbonne Universit\'e, Paris, France}
\affiliation{20}{European Space Agency -- ESRIN, Frascati, Italy}
\affiliation{21}{Skidaway Institute of Oceanography, University of Georgia, Savannah, GA, USA}
\affiliation{22}{Department of Physics and Physical Oceanography,\\ Memorial University of Newfoundland and Labrador, St. John's, NL, Canada}
\affiliation{23}{Numerical Modelling and Prediction Research Division,\\ Environment and Climate Change Canada, Quebec City, QC, Canada}
\affiliation{24}{Institut des Sciences de la Mer, Universit\'e du Qu\'ebec \`a Rimouski, Rimouski, QC, Canada}
\affiliation{25}{Centre for Fisheries and Ecosystem Research,\\ Fisheries and Marine Institute of Memorial University, St. John's, NL, Canada}
\affiliation{26}{Jet Propulsion Laboratory, California Institute of Technology, Pasadena, CA, USA}
\affiliation{27}{LMD/IPSL, \'Ecole Normale Sup\'erieure -- PSL, Paris, France}
\affiliation{28}{Earth Observation Section, Earth Systems Research and Integration Division,\\ Environment and Climate Change Canada, Dorval, QC, Canada}
\affiliation{29}{U.S. Naval Research Laboratory, Ocean Sciences Division,\\ Stennis Space Center, Hancock County, MS 39529, USA}
\affiliation{30}{Aix Marseille Univ., Toulon University, CNRS, IRD, MIO UM 110, Marseille, 13288, France}
\affiliation{31}{Service Hydrographique et Oc\'eanographique de la Marine (SHOM), Brest, 29200, France}
\affiliation{32}{Onsala Space Observatory, Department of Physics and Astronomy,\\ Chalmers University of Technology, Gothenburg, Sweden}
\affiliation{33}{Scripps Institution of Oceanography, University of California San Diego, La Jolla, CA, USA}
\affiliation{34}{Institut de Ci\`encies del Mar (ICM), CSIC, Barcelona, Spain}
\affiliation{35}{Fisheries and Oceans Canada, Institute of Ocean Sciences, Sidney, BC, Canada}
\affiliation{36}{University of Tasmania, Hobart, Australia}
\affiliation{37}{Department of Oceanography, University of Hawai'i at M\=anoa, Honolulu, HI, USA}
\affiliation{38}{University of Southern Mississippi, 1020 Balch Blvd, Stennis Space Center, MS 39529, USA}
\affiliation{39}{Key Laboratory of Physical Oceanography, Ocean University of China, Qingdao, China}
\affiliation{40}{Frontiers Science Center for Deep Ocean Multispheres and Earth System,\\ Ocean University of China, Qingdao, China}
\affiliation{41}{Laoshan Laboratory, Qingdao, China}
\affiliation{42}{Remote Sensing Division, U.S. Naval Research Laboratory, Washington, DC, USA}
\affiliation{43}{School of Earth and Oceans and UWA Oceans Institute,\\ University of Western Australia, Crawley, Western Australia, Australia}
\affiliation{44}{Defence Research and Development Canada (DRDC), Qu\'ebec, QC, Canada}
\affiliation{45}{Balearic Islands Coastal Observing and Forecasting System (SOCIB), Palma, Spain}
\affiliation{46}{Leibniz Institute for Baltic Sea Research Warnem\"unde (IOW), Rostock, Germany}
\affiliation{47}{Coastal Studies Institute, East Carolina University, Wanchese, NC, USA}
\affiliation{48}{School of Ocean Sciences, Bangor University, UK}
\affiliation{49}{Applied Physics Laboratory, University of Washington, Seattle, WA, USA}
\affiliation{50}{Blue Earth Systems, Inc., Alexandria, VA, USA}
\affiliation{51}{Department of Earth, Marine and Environmental Sciences,\\ University of North Carolina at Chapel Hill, Chapel Hill, NC, USA}
\affiliation{52}{Florida State University, Tallahassee, FL, USA}
\affiliation{53}{California Institute of Technology, Pasadena, CA, USA}
\affiliation{54}{Science and Technology Branch,\\ Environment and Climate Change Canada, Gatineau, Quebec, Canada}
\affiliation{55}{Univ Rouen Normandie, Universit\'e Caen Normandie, CNRS,\\ Normandie Univ, M2C UMR 6143, F-76000 Rouen, France}
\affiliation{56}{Datlas, Grenoble, France}
\correspondingauthor{Jinbo Wang}{jinbo.wang@tamu.edu}
\begin{keypoints}
\item 26 field campaigns from a global community were organized and conducted with a unified goal of evaluating SWOT measurements.
\item Remaining challenges include uncertainty in derived velocity, correlated errors, geophysical corrections, mean sea surface, and sea ice.
\item This global validation coalition sets a model for future international collaboration and satellite missions.
\end{keypoints}

\begin{abstract}
The Surface Water and Ocean Topography (SWOT) mission, launched on 16 December 2022, focuses on two-dimensional sea surface height (SSH) at small mesoscale and submesoscale wavelengths (10--100~km). We synthesize the first three years of regional validation, organized largely through the Adopt-A-Crossover (AdAC) consortium by a global community. At the California crossover, the KaRIn error spectrum is at least a factor of two below the SSH requirement at 20--100~km wavelengths, and about a factor of four if half of the residual is assigned to the in~situ array. The comparison demonstrated that upper-ocean steric component dominates the small-scale SSH signal in that region. Campaigns by the international community report KaRIn performance consistent with this result in several independently validated regimes. Remaining challenges include instrument noise below about 50~km, correlated instrument and platform errors at longer wavelengths, wet-troposphere corrections near coasts and across small atmospheric fronts, residual mean-sea-surface error that can look like submesoscale signal, and sparse sampling by the 21-day repeat orbit. At high latitudes, sea-ice and lead classification need improvement. We close with suggested best practices and the case for sustaining SWOT and this coordinated validation model.
\end{abstract}

\section*{Plain Language Summary}
SWOT was designed as the next generation of satellite altimetry: two-dimensional sampling with low noise, intended to resolve smaller mesoscale and submesoscale SSH structure. That capability opens applications in oceanography and coastal hydrology and requires validation of fine-scale two-dimensional SSH fields that earlier observing systems did not provide. We summarize a global validation effort to assess SWOT accuracy for sea surface height, water surface elevation, surface waves, and wind, and its skill for derived surface velocity. Remaining challenges include instrument noise in higher-order derivatives used for velocity, geophysical correlated-error corrections, and residual small-scale mean sea surface from the unresolved geoid. The results document a global validation coalition and provide a basis for applications and for further improvement of SWOT data products.

\section{Introduction}

The Surface Water and Ocean Topography (SWOT) mission, launched on 16 December 2022, measures small-scale sea surface height, an essential dynamical variable for ocean circulation and the energy budget \cite{Morrow.Farrar.2019, Fu.Dibarboure.2024, Archer.Fu.2025}. SWOT was developed over two decades by NASA and CNES, with contributions from the Canadian and UK space agencies. Prior to the launch of SWOT, sea surface height anomaly (SSHA) fields at 10--100~km were largely unobserved, especially at global scale. Along-track nadir altimeters measure one-dimensional SSH profiles at resolutions coarser than 50~km and cannot resolve two-dimensional structures smaller than 50~km. Interpolation methods have been used to fill the gaps, but they alter both the shape and the amplitude of SSH, and both matter dynamically~\cite{Amores.Jorda.2018}. SWOT was designed for two-dimensional sampling of those fields. SWOT carries a Ka-band Radar Interferometer (KaRIn) that measures SSH on two 50-km-wide swaths separated by a 20-km nadir gap, for a total span of 120~km. The SWOT Science Requirements Document (D-61923 Rev~B) sets ocean SSH resolving capability for significant wave height below 2~m and for wavelengths of 15~km and longer: baseline about 15~km (68\%) and about 30~km (95\%), and threshold about 25~km (68\%) and about 35~km (95\%) \cite{science-requirement}. This capability enables studies of small eddies and fronts that are central to ocean energy exchange, climate processes, and marine ecosystems. High-resolution models indicate that a substantial fraction of eddy kinetic energy, vertical exchange, and lateral stirring is concentrated at these scales, particularly in regions of strong currents and sharp density fronts \cite{Su.Menemenlis.2018,Taylor.Thompson.2022}, but these predictions remain largely unverified for the global ocean.

Satellite ground validation is essential for a pathfinding mission like SWOT. Testing the mission's spectral requirement \cite{error-budget} required ground-truth SSH at sub-centimeter accuracy and new in~situ strategies. Pre-launch studies showed hydrostatic SSH-budget closure to $\mathcal{O}(1$--3)~cm RMS and sub-centimeter steric-height feasibility in favorable regimes \cite{Wang.Stalin.2022}. Early assessment was also needed across dynamical regimes and seasons. The community used the high-frequency sampling of the initial calibration and validation phase (Sec.~\ref{sec:measurement}) \cite{Morrow.Farrar.2019}. An Adopt-A-Crossover (AdAC) consortium, endorsed by the international CLIVAR program, mobilized field programs across the global ocean, combining ships, gliders, moorings, drifters, aircraft, and land-based instruments \cite{swotadac_campaigns}. Pre-launch studies developed the observing and sampling strategy \cite{Wang.Menemenlis.2019,dOvidio.Morrow.2019,Rousselet2019,BarceloLlull2021Currents,Wang.Stalin.2022,BarceloLlull2023Sampling}. Coordinated post-launch campaigns then characterized SWOT performance and its main limitations within three years. Together they established accuracy for SSH, water surface elevation (WSE), significant wave height (SWH), wind speed, and derived surface velocity, and identified the remaining technical challenges. The AdAC model distributed cost, enhanced diverse participation and created opportunities for early-career scientists, who became a driving force after launch. SWOT-AdAC provides a template for future satellite calibration and validation (Cal/Val).

In this paper we review the early SWOT community validation effort. Section~\ref{sec:measurement} describes the KaRIn measurement and data products; Section~\ref{sec:framework} presents the validation framework, observing systems, and campaign portfolio; Sections~\ref{sec:ssh}--\ref{sec:seaice} review results by measured quantity; Section~\ref{sec:challenges} synthesizes the cross-cutting error sources and best practices; and Sections~\ref{sec:outlook}--\ref{sec:conclusions} provide the synthesis and conclusions. We provide supporting equations, product tables, metric tables (\ref{app:methods}), and detailed campaign descriptions (\ref{app:campaigns}) in the appendices.

\section{The SWOT measurement and its data products}
\label{sec:measurement}

KaRIn uses two Ka-band antennas on a 10-m boom to form an interferometric baseline, enabling two-dimensional measurement \cite{rodriguez2018wide,swot-atbd,durand2010}. The phase difference between the two coherent echoes, together with the radar range and precise orbit, gives SSH on two roughly 50-km-wide swaths on either side of a 20-km nadir gap, for a total cross-track span of about 120~km. A Jason-class nadir altimeter fills the gap. Like earlier altimeters, it times a pulse along a single narrow track \cite{chelton2001}, and it links SWOT to the long nadir-altimetry record.

The KaRIn error budget was evaluated before launch to test whether the instrument could meet the science requirement. KaRIn SSH errors fall into two categories: white ``KaRIn random noise'' and correlated errors. Random noise affects all scales, while correlated errors dominate at larger scales \cite{error-budget,Peral.Srinivasan.2024}. The random noise is white in theory, but its level depends on sea state (wave height) and on cross-swath distance from nadir, so it varies in space.

The correlated error has a red spectrum, with most of its variance at long wavelengths. Residual roll and phase errors tilt the measured surface across the swath. Orbit, attitude, and geophysical corrections further add long-wavelength uncertainty. The roll, phase, and baseline errors therefore appear as low-order cross-track polynomials, as expected from pre-launch simulations \cite{error-budget} and confirmed in flight \cite{Peral.Srinivasan.2024,Jacobs.Bartels.2025,Ubelmann.Cadier.2024}. Because their shape is known, these terms can be estimated and removed. Calibration at Level~2 uses SWOT crossovers, and Level~3 adds constraints from the nadir altimeter constellation. Together they remove most of the polynomial error in the open ocean. After Level~3 calibration, residual errors are at the centimeter level, and systematic errors comparable to the geophysical signal occur only beyond about 5{,}000~km \cite{Ubelmann.Cadier.2024}. \citeA{Jacobs.Bartels.2025} report product-dependent residual-error crossings near 1{,}428~km (PIC) and 2{,}500~km (version PGC). The full error treatment is deferred to Section~\ref{sec:challenges}.

SWOT data are distributed at three processing levels, and each level suits a different validation question. Level~2 (L2) products are generated and vetted by the SWOT mission. They provide geophysical SSH from KaRIn across the swath and from the nadir altimeter along track, together with KaRIn estimates of SWH and wind speed. The L2 ``Expert'' variant keeps the diagnostic fields and quality flags needed to trace an error to its source, which makes it the natural choice for diagnosing regional error. Level~3 (L3) and Level~4 (L4) products are community contributions. L3 products harmonize SWOT with the other nadir altimeters and cross-calibrate against them \cite{aviso_swot_l3_duacs_2023,Dibarboure.Anadon.2025}. This improves multi-mission consistency, but it also makes L3 partly dependent on the altimeters used as references, which matters when those altimeters are used to validate SWOT. The experimental L4 products from the Data Unification and Altimeter Combination System (DUACS) blend all SSHA measurements onto a uniform latitude--longitude grid to map sea-level anomaly, dynamic topography, and geostrophic velocity \cite{aviso_duacs_l4_swot_2024,duacs_l4_handbook_2024,Ballarotta.Dibarboure.2025}. Mapping fills spatial and temporal gaps but smooths out small-scale features present in L2 and L3. A CNES/AVISO L3 sea-state product adds two-dimensional SSHA spectra and swell parameters \cite{AvisoWindWaveHandbook2025,Ardhuin.Legresy.2024}. \ref{app:methods} (Table~\ref{tab:swot_ssh_summary}) summarizes the products most relevant to regional validation.

SWOT has flown in two orbital phases. During the fast-sampling (Cal/Val) phase the orbit repeated every 0.99349~days, giving more than 180 snapshots at crossovers over three months. These daily time series are well suited to evaluating instrument performance and fast-evolving processes, at the cost of spatial coverage. Most field campaigns timed their in~situ sampling to this phase. In July 2023 the satellite was moved to its nominal 20.86455-day science orbit, providing near-global coverage to $\pm$77.7$^\circ$ latitude, with a mid-latitude repeat of about 10~days \cite{swot_user_handbook2024}. The number of samples per cycle varies with latitude because neighboring swaths overlap.

\section{Validation framework and the global campaigns}
\label{sec:framework}

KaRIn's two-dimensional, small-scale measurement changes how altimetry is validated. Conventional altimetry calibration uses pointwise comparison at dedicated sites such as Corsica and Bass Strait \cite{Bonnefond.Exertier.2021,Watson.Coleman.2011}. Science validation of nadir altimetry also uses along-track wavenumber spectra \cite{Xu.Fu.2011,Xu.Fu.2012}. SWOT measures two-dimensional SSHA, so validation must be scale-aware. A single RMS difference is dominated by the most energetic scales, usually the mesoscale, and says little about accuracy at scales below about 100~km, where SWOT adds new information. One can use wavenumber spectra and structure functions to separate signal and error by spatial and temporal scales.

The mission's distinctive science requirement is to resolve SSH across wavelengths from $\sim$15 to 1000~km \cite{science-requirement}, expressed in wavenumber space. This design is rooted in nadir-altimetry studies of geostrophic ocean turbulence. Mesoscale variability dominates SSHA and is already resolved by nadir-altimeter constellations \cite{Chelton.Samelson.2011,Morrow.Traon.2012}. Resolving the submesoscale signal, an order of magnitude weaker, therefore requires spectrum-based validation.

The requirement was specific and narrow by design. After averaging over 7.5~km cross-swath, the combined error spectrum should not exceed $E(k)=2+0.00125\,k^{-2}$~cm$^2$/cycle/km \cite{error-budget,Wang.Flexas.2017}. The error is defined as the difference between SWOT SSHA after conventional altimeter corrections (orbit, dry/wet troposphere, ionosphere) and independently observed true SSHA. In practice the satellite--ground-truth difference inherits errors from both observing systems. Because SWOT instrument noise is low, the in~situ ground truth needs equal or higher accuracy.

Testing this requirement directly is very demanding, because the ground instruments must lie on a line so that a spectrum can be computed. The California Cal/Val array was designed as a linear array with 11 profiling moorings spaced nominally 10~km apart and gliders in between as risk mitigation \cite{Wang.Fu.2025}. Most community campaigns used instruments at irregular positions, such as drifters, gliders, and tide gauges. Their validation is more flexible and commonly uses structure functions and spatial differencing. These metrics need only the SSH difference between pairs of points at known separation, so they work with irregular sampling. The SSH difference between two points is also associated with velocity, which links SSH accuracy to kinetic energy accuracy.

Whatever the metric, each campaign needs an in~situ estimate of SSHA. There are two ways to obtain this estimate. The geodetic method directly observes SSHA at the surface, for example with GNSS/GPS buoys or airborne lidar. It measures the total height directly, but requires a precise height reference and averaging over surface waves, which are often the dominant source of noise and errors.  The oceanographic method uses subsurface measurements from conductivity--temperature--depth (CTD) sensors and bottom pressure. Density profiles give the steric height of the sampled layer, and bottom pressure adds the contribution from mass changes in the water column (bottom pressure can also contain baroclinic signals). Both follow from vertical integration of the hydrostatic equation, an assumption valid at scales of several kilometers and larger. Open-ocean SSHA variability partitions into bottom-pressure, inverse-barometer, and steric terms; nearshore, WSE decomposes into tide, surge, wave, discharge, and baroclinic contributions (\citeNP{Woodworth.Melet.2019}; \ref{app:methods}, Eqs.~\ref{eq:ssh_hydro_start}--\ref{eq:coastalH}). Here surge means storm surge, the rise in sea level driven by wind stress and low atmospheric pressure during storms. No single campaign measures all terms, so each campaign's assumptions and priorities shape how its validation results are interpreted.

These two observation approaches shaped the choice of instruments. Mission validation at the California crossover collected in~situ hydrography \cite{Wang.Fu.2025}, GPS SSHA \cite{Ho.Stalin.2025}, and lidar \cite{Bohe.Boas.2025,simard_airswot_2023}. The global effort expanded the instrument set to moorings, drifters, gliders, tide gauges, wave buoys, and ADCPs \shortcite{Tchonang.Fu.2026,Wang.Fu.2025,Verger-Miralles.Pascual.2025d0d,Demol.Ponte.2026,Han.Klymak.2026,Bendinger2026sub}; GNSS buoys for absolute height and wave height \cite{Hay.Bohe.2025,Ho.Stalin.2025}; GNSS interferometric reflectometry (GNSS-IR) for coastal water levels and waves \cite{Williams2020,purnell_precise_2021}; high-frequency radar (HFR) for surface currents; uncrewed surface vehicles (USVs) such as Wave Gliders; and expendable and underway sensing (XBTs, thermosalinographs) in remote regions.

\begin{sidewaysfigure}[p]
    \centering
    \includegraphics[width=\linewidth,height=0.85\textwidth,keepaspectratio]{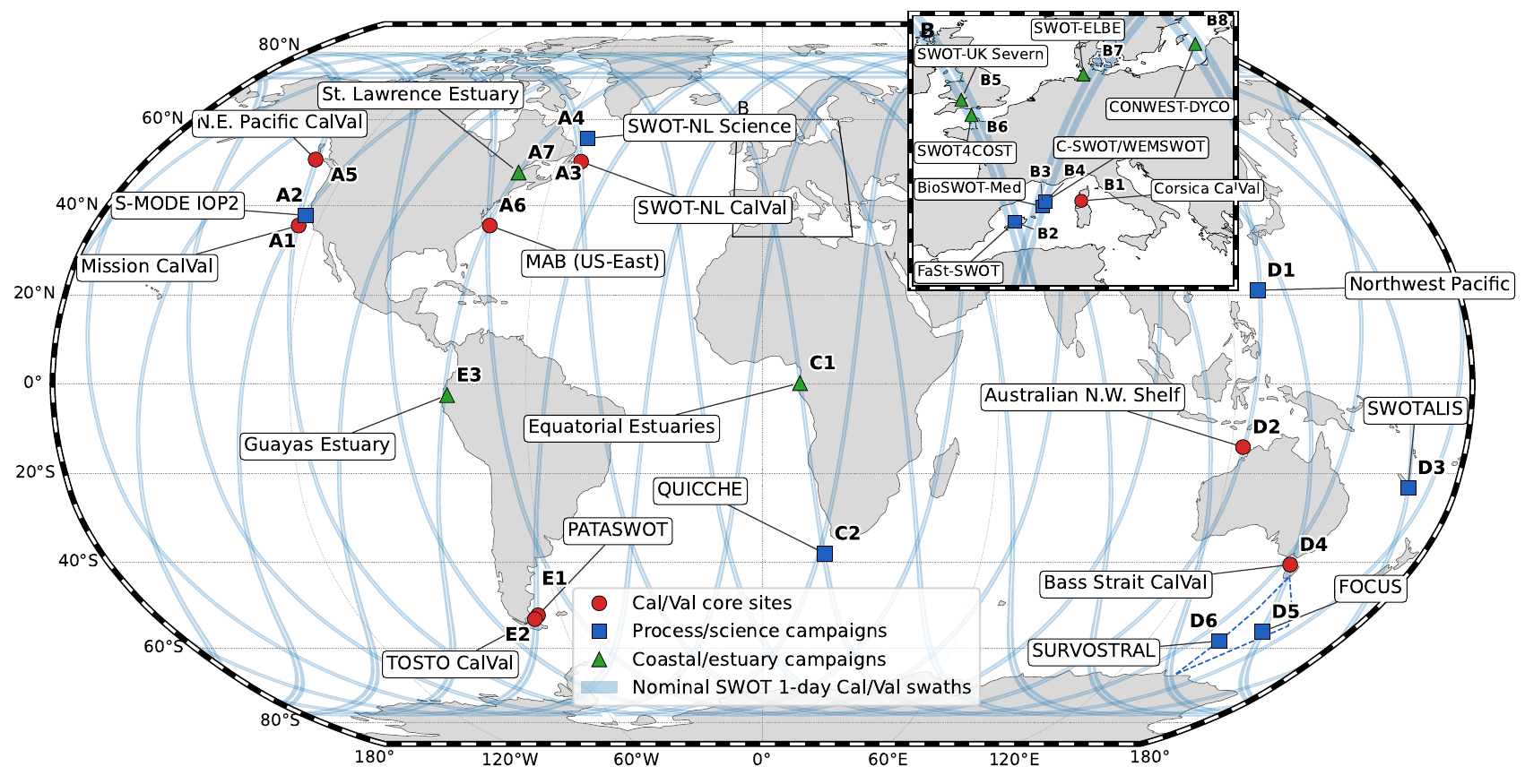}
    \caption{Global distribution of the SWOT regional validation campaigns in the open ocean and coastal regions. Symbols and labels follow Table~\ref{tab:campaigns}. Transparent blue bands show the nominal KaRIn swaths of the 1-day fast-sampling orbit (Cal/Val phase, April-July, 2023). The inset shows the European campaigns (B). C1 (equatorial estuaries) is plotted at the Komo estuary and also covers the Guayas estuary (E3). D6 (SURVOSTRAL) is a repeat transect and is drawn as a dashed line. }
    \label{fig:global_map}
\end{sidewaysfigure}

We include 26 campaigns (Fig.~\ref{fig:global_map}, Table~\ref{tab:campaigns}): open-ocean Cal/Val sites, process studies in targeted dynamical regimes, and coastal-to-estuarine campaigns. They span the quiescent Mediterranean, the energetic Antarctic Circumpolar Current (ACC) and western boundary currents, and depths from the abyssal ocean to estuaries. Campaigns generally followed a common framework: compare SSH against geodetic or steric references, compare in~situ velocities with those derived from SSH gradients, or use the two-dimensional fields to interpret spatial structure. Beyond SSH, the campaigns also validated SWH, wind speed, mean sea surface, and sea-ice freeboard and leads. Per-campaign instrumentation and findings are in \ref{app:campaigns}. The results below are organized by measured quantity.

\begin{sidewaystable}[p]
\centering
\scriptsize
\begin{tabular}{c l l c c c c c c c c c c c c c}
\hline
ID & Campaign & Period
& Moor. & Glid. & Drif. & Float & CTD & MVP & ADCP
& TG & GNSS(IR) & XBT
& USV & Air & Radar \\
\hline
\textcolor{red}{\large$\bullet$}~A1 & Mission CalVal & 03/23--09/23 & 11 & 2 & -- & -- & \checkmark & -- & \checkmark & -- & 7 & -- & -- & 1 & -- \\
\textcolor{blue}{\large$\blacksquare$}~A2 & S-MODE IOP2 & 03/23--06/23 & -- & 11 & 138 & 14 & 1 & 1 & 1 & -- & -- & -- & 9 & 3 & -- \\
\textcolor{red}{\large$\bullet$}~A3 & SWOT-NL CalVal & 03/23--07/23 & 3 & 2 & -- & -- & -- & -- & 1 & -- & -- & -- & -- & -- & -- \\
\textcolor{blue}{\large$\blacksquare$}~A4 & SWOT-NL Science & 09/23--09/24 & 5 & -- & 49 & -- & 160 & -- & 4 & -- & -- & -- & -- & -- & -- \\
\textcolor{red}{\large$\bullet$}~A5 & N.E. Pacific CalVal & 05/23--07/23 & 2 & 1 & 24 & -- & -- & -- & -- & 3 & -- & -- & -- & -- & -- \\
\textcolor{red}{\large$\bullet$}~A6 & MAB (US-East) & 03/23--09/23 & 1 + 6 CPIES & 4 & -- & -- & -- & -- & \checkmark & -- & -- & -- & -- & 1 & 3 \\
\textcolor{green}{\large$\blacktriangle$}~A7 & St.~Lawrence Estuary & 03/23--ongoing & -- & -- & -- & -- & -- & -- & -- & 18 & 13 (13) & -- & -- & 2 & 3 \\
\textcolor{red}{\large$\bullet$}~B1 & Corsica CalVal & 08/23--08/26 & -- & -- & -- & -- & -- & -- & -- & 2 & 1 & -- & -- & -- & -- \\
\textcolor{blue}{\large$\blacksquare$}~B2 & FaSt-SWOT & 04/23--05/23 & -- & 2 & 45 & -- & \checkmark & \checkmark & \checkmark & -- & -- & -- & -- & -- & 1 \\
\textcolor{blue}{\large$\blacksquare$}~B3 & BioSWOT-Med & 04/23--05/23 & -- & 5 & 65 & 6 & 1 & 1 & 1 & -- & -- & -- & -- & -- & -- \\
\textcolor{blue}{\large$\blacksquare$}~B4 & C-SWOT/WEMSWOT & 03/23--04/23 & -- & -- & 50 & -- & -- & 2 & 2 & -- & 2 & -- & 1 & -- & -- \\
\textcolor{green}{\large$\blacktriangle$}~B5 & SWOT-UK Severn & 04/23--07/23 & 2 & -- & -- & -- & -- & -- & -- & 6 & (3) & -- & -- & 5 & -- \\
\textcolor{green}{\large$\blacktriangle$}~B6 & SWOT4COST & 03/23--07/23 & -- & -- & -- & -- & -- & -- & -- & 16 & \checkmark & -- & -- & -- & -- \\
\textcolor{green}{\large$\blacktriangle$}~B7 & SWOT-ELBE & 07/23--ongoing & -- & -- & -- & -- & -- & -- & -- & \checkmark & \checkmark & -- & -- & -- & -- \\
\textcolor{green}{\large$\blacktriangle$}~B8 & CONWEST-DYCO & 04/23 & 3 & -- & -- & -- & \checkmark & -- & 1 & -- & -- & -- & -- & -- & -- \\
\textcolor{green}{\large$\blacktriangle$}~C1 & Equatorial Estuaries & 04/23--07/23 & -- & -- & -- & -- & -- & -- & \checkmark & 15 & -- & -- & -- & 1 & -- \\
\textcolor{blue}{\large$\blacksquare$}~C2 & QUICCHE & 03/23--06/23 & 2 & 3 & 200 & 9 & 22 & -- & -- & -- & -- & -- & 3 & -- & -- \\
\textcolor{blue}{\large$\blacksquare$}~D1 & Northwest Pacific & 03/23--06/23 & 4 & -- & -- & -- & \checkmark & -- & \checkmark & -- & -- & -- & -- & -- & -- \\
\textcolor{red}{\large$\bullet$}~D2 & Australian N.W. Shelf & 04/23--06/23 & 3 & 6 & 10 & -- & -- & -- & 4 & -- & -- & -- & -- & -- & -- \\
\textcolor{blue}{\large$\blacksquare$}~D3 & SWOTALIS & 03/23--11/23 & 3 & -- & -- & -- & 343 & -- & 3 & -- & 1 & 36 & -- & -- & -- \\
\textcolor{red}{\large$\bullet$}~D4 & Bass Strait CalVal & 04/23--07/23 & 3 & -- & -- & -- & -- & -- & -- & 1 & 13 & -- & -- & -- & -- \\
\textcolor{blue}{\large$\blacksquare$}~D5 & FOCUS & 11/23--03/24 & 1 & 3 & 12 & 5 & 110 & 1 & -- & -- & -- & -- & -- & -- & -- \\
\textcolor{blue}{\large$\blacksquare$}~D6 & SURVOSTRAL & 12/23 & -- & -- & -- & -- & -- & -- & -- & -- & -- & 400 & -- & -- & -- \\
\textcolor{red}{\large$\bullet$}~E1 & PATASWOT & 04/23--07/23 & 2 & -- & -- & -- & -- & -- & -- & 1 & -- & -- & -- & -- & 2 \\
\textcolor{red}{\large$\bullet$}~E2 & TOSTO CalVal & 04/23--07/23 & 1 & -- & -- & -- & -- & -- & -- & -- & -- & -- & -- & -- & 3 \\
\textcolor{green}{\large$\blacktriangle$}~E3 & Guayas Estuary & 03/23--ongoing & -- & -- & -- & -- & -- & -- & -- & \checkmark & -- & -- & -- & -- & -- \\
\hline
\end{tabular}
\caption{Summary of SWOT calibration/validation and process campaigns, grouped by regional ID (A--E). Symbols denote campaign class: \textcolor{red}{\large$\bullet$}~Cal/Val core sites, \textcolor{blue}{\large$\blacksquare$}~process/science campaigns, and \textcolor{green}{\large$\blacktriangle$}~coastal/estuary campaigns. Moor.: moorings (CPIES: current and pressure sensor equipped inverted echo sounders); Glid.: gliders; Drif.: drifters; Float: profiling floats; CTD: ship-based CTD systems; MVP: Moving Vessel Profiler; ADCP: acoustic Doppler current profiler; TG: tide gauge; GNSS(IR): GNSS systems, GNSS-IR subset in parentheses; XBT: expendable bathythermographs; USV: uncrewed surface vehicles; Air: airborne observations; Radar: wave or HF radar.}
\label{tab:campaigns}
\end{sidewaystable}

\section{Sea surface height}
\label{sec:ssh}

SSH is the primary observable and target of SWOT. Here, we present the SSH results from the most direct test, geodetic comparison of absolute height, to the spectral requirement, and then to energetic, coastal, and high-latitude regimes, as the assumptions behind the California result are not expected to be universally valid.

\subsection{Geodetic validation}

The most direct test of absolute SSH is geometric comparison against geodetically referenced heights. In Bass Strait, \citeA{Hay.Bohe.2025} formed double differences of SWOT and GNSS SSH between nine buoys 10--80~km apart. Each difference is SWOT minus GNSS at one buoy minus the same quantity at a second buoy. This removes errors common to both locations, such as the absolute bias, and leaves the error that varies over the buoy separation. They found high-frequency KaRIn noise of 1.8--7.0~mm (2-km product) and 11.1--13.0~mm (unsmoothed) at 10-km separation, well below the corresponding mission noise requirements of 9.1~mm and 54.8~mm. The Corsica facility extended the Ajaccio/Senetosa absolute satellite altimetry calibration site, with a GNSS reference surface spanning a KaRIn half-swath. It reported a mean standard error of the KaRIn SSH bias of 4.5~mm over cycles 002--038 (pass~\#001; $\sim$2000~km$^2$), falling to 1.6~mm near the basin center and rising toward the coast and swath edges \cite{Bonnefond.Laurain.Exertier.Calzas.2026}. An update with the reprocessed Version~D (D0) product over cycles 002--055 (August 2023--August 2026) reduces the mean standard error to 3.0~mm, below 2~mm near the basin center and up to 7.3~mm locally (P.~Bonnefond, unpublished data; \ref{app:campaigns}). Geodetic validation also identified the wet-troposphere correction as a limitation. The Bass Strait buoys revealed wet-path-delay variability exceeding the SWOT error budget by up to a factor of two over length scales less than 80~km, producing centimeter-level residuals on days of high atmospheric variability \cite{Hay.Beardsley.2025}. Water vapor delays the radar signal, and this delay changes over short distances when the atmosphere is humid and variable. The microwave radiometer that measures the delay has a footprint larger than these coastal gradients, so its retrievals can be degraded by land contamination near the coast in addition to the inaccuracy of water vapor contain at small scales.

\subsection{Spectral requirement}

The mission science requirement was validated in the California Current, where \citeA{Wang.Fu.2025} compared KaRIn SSHA against 11 upper-ocean profilers resolving steric height. In the 20--100~km band, SWOT agreed with mooring steric height at sub-centimeter levels (mean absolute difference 4.4~mm). No significant SWH dependence was detected at this site, suggesting that residual terms other than KaRIn random noise dominated the SWOT--mooring difference. This approach had two assumptions: that upper-ocean steric height dominates the sub-100~km SSH budget, and that correlated errors dominate above 100~kmm, which have been validated by the comparison results. A caveat is that other dynamical regimes may require different instrumentation. The wet-troposphere correction introduces small-scale errors \cite{Hay.Beardsley.2025} which can be important near the coast. Deep-ocean and bottom-pressure terms can be important to the SSH budget in energetic western boundary regions. 

The California test uses the ocean circulation state as the reference, so its result depends on how completely the moorings capture the instaneous dynamic SSH signal. A complementary test uses a reference that does not change in time. Over the Foundation Seamounts in the South Pacific, the seafloor produces a strong, static geoid signal in sea-surface slope, while short-wavelength oceanographic slope variability is 50--100 times smaller. A reference slope field built from nadir altimetry, multibeam bathymetry, and ship gravity therefore provides an independent benchmark for KaRIn slope precision and resolution \cite{Yu.Wang.2024}. This test also extends to sea states outside the SWH~$<$~2~m condition of the science requirements. At a typical SWH of 4~m, a single cycle gave a sea-surface-slope precision of about 2.6~$\mu$rad and an effective resolution of 13--14~km, defined as the wavelength where coherence with the reference falls to 0.5. Even though slope noise increased with SWH, stacking 60 or more repeat cycles improved the precision to about 1.2~$\mu$rad and the resolution to about 8~km \cite{Yu.Wang.2024}. These values describe instrument performance at a quiet site with a strong static signal. In energetic regions, the ocean signal itself dominates short-wavelength SSH, and the validations below address that case.

\subsection{Resolving eddies and internal tides}

Energetic regimes validate SWOT under conditions very different from the quiescent California Current. In the southwestern Pacific, south of New Caledonia, semidiurnal internal tides produce SSHA up to 10~cm; SWOT captures them with centimeter accuracy. There, SSHA estimation requires a bottom-pressure contribution in addition to steric height, and existing internal-tide corrections underestimate the signal \cite{Bendinger2026sub}. At the California crossover, phase-locked baroclinic tides estimated from KaRIn SSHA account for roughly 75\% of the semidiurnal baroclinic variance observed by the in~situ mooring array \cite{Zaron.Waterhouse.2026}. Off the Amazon shelf, track-specific SWOT harmonic results reduced residual coherent-tide variance more than the High Resolution Empirical Tide (HRET) model \cite{Zaron.2019} during the Cal/Val record, especially after PCA isolated coherent mode-1 and mode-2 structure \cite{Tchilibou.Arbic.2024}.

In terms of energetic eddies, \citeA{Verger-Miralles.Pascual.2025d0d} found that SWOT captured the $\sim$3~cm sea-level gradient across a 25-km-radius intrathermocline eddy with a root mean square difference (RMSD) of 0.62~cm in Balearic Sea, a 24\% improvement over DUACS. Off Vancouver Island, SWOT gave the first detection of a California Undercurrent eddy (cuddy) and resolved spiral arms and filaments that DUACS smooths out. In the eddy core, SWOT absolute dynamic topography exceeded DUACS by more than 2~cm, and the peak geostrophic speed was about 67\% higher (0.25 versus 0.15~m\,s$^{-1}$). Glider sections placed the eddy core in a lens at 100--500~m depth centered near 150~m \cite{Berden.Klymak.2026}. In the North Atlantic (about 25--50$^\circ$N, 80--10$^\circ$W; August 2023--May 2025), feature-based tracking of GLORYS reanalysis eddies against AVISO DUACS and SWOT MIOST $1/8^\circ$ maps yields similar probability-of-detection and false-alarm skill for both L4 references. Both maps share nadir-altimetry content and are therefore only partially independent of conventional altimetry when used as a SWOT reference \cite{Mauriello.Smith.2026}. 

Separating instrument noise from balanced and unbalanced motion below $\sim$70--100~km remains difficult \cite{Torres.Fu.2018tct,Qiu.Menemenlis.2019}. Structure-function analyses attribute the unexpectedly shallow ($k^{-2}$) SSHA spectrum to a mixture of cross-track-dependent KaRIn noise, internal waves, and eddies whose quantitative partition remains unresolved \cite{Kachelein.Schofield.2025}. Consequently, validation in eddy and frontal applications increasingly tests dynamical consistency with in~situ data, sea surface temperature, and ocean color \cite{Fortunato.Pascual.2025,Verger-Miralles.Pascual.2025d0d,CoadouChaventon.Swart.2025,Auditore2026}. Comparisons with nadir altimeters remain essential for long-wavelength reference and crossover diagnosis of residual roll and phase errors, though they under-sample swath-structured errors and can alias energetic internal tides \cite{Jacobs.Bartels.2025,Hart-Davis.Nielsen.2024,Poli.Dissez.2025}. Ocean models and data assimilation can provide a further test. At the basin scale, high-resolution ocean models are consistent with SWOT \cite{Fouchet2025}. In the Arabian Gulf, independent SWOT fast-sampling SSH (spatially averaged to about 6~km) validates a 1~km MITgcm--DART hybrid ensemble Kalman filter that assimilates nadir L3 SSH, SST, and in~situ profiles (SWOT withheld). The hybrid analyses reduced a Gulf of Oman SWOT RMSD hotspot that is above 10~cm relative to GLORYS and better matched SWOT temporal spectral slopes of $-1$ to $-2$ in the 2--20~day band (GLORYS $-3$ to $-4$) \cite{Raboudi.Sanikommu.2026}. In the East Australian Current, assimilating SWOT KaRIn L3 into a regional ROMS 4D-Var system improves eddy SSH geometry and evolution relative to otherwise identical runs that omit SWOT \cite{Kerry.Roughan.Keating.2026}. The same system also assimilates subsurface temperature from the Fishing Vessel Observation Network (FVON), which provides widespread, high-resolution, crowd-sourced temperature profiles from fishing vessels. In case studies checked against independent cruise, glider, drifter, and FVON data, SWOT improved the surface expression and evolution of eddies, and FVON constrained the vertical thermal structure. Small errors in the placement of surface features still produced large errors in subsurface temperature. Sustained subsurface observations therefore remain complementary to SWOT in data-assimilative systems \cite{Kerry.Roughan.Keating.2026}.

\subsection{Coastal and estuarine}

Near the coast, the validation of SWOT data relies mainly on tide gauges, and the results depend on the distance from the coast, the corrections applied, and the local ocean conditions. \citeA{Auditore2026} tracked the alongshore propagation of a small Western Mediterranean eddy through the fast-sampling phase, corroborated by SST and ocean color. Distance-banded comparisons with 25 tide gauges likewise show regime-dependent nearshore skill across East Asia and the U.S. West Coast \cite{Zhu.Shen.2025}. In the Baltic, KaRIn sea level agrees with geoid-referenced coastal tide gauges to $\sim$13~cm \cite{Kupavh.Soomere.2024}. Against three Spanish tide gauges over 28 cycles, Version~C KaRIn SSHA gave mean standard deviations of differences of 7.4--12.2~cm within 100~km of each gauge; Sentinel-3A was 4--24\% better, the ECMWF wet-troposphere correction matched the radiometer with more valid coastal cells, and FES generally outperformed GOT \cite{GomezEnri.ArribasRodriguez.2026}. Near the Onsala gauge, 2~km from the coast, the SWOT L3 low-resolution unsmoothed product gives a standard deviation of differences of 6--7~cm, compared with 22~cm for Sentinel-6A fully focused SAR \cite{Fenoglio.Kusche.2026}. SWOT also captured the sea-level signature of the 2023 Major Baltic Inflow cross-validated against Danish-strait tide gauges \cite{Esselborn.Sulzbach.2025pqi}.

On continental shelves, nonlinear internal waves produce SSHA signals at sub-kilometer scales. On the Australian Northwest Shelf, three moorings about 25~km apart (245--310~m depth) under SWOT pass~021 sampled these waves during 42 fast-sampling overpasses (22 April to 1 June 2023). The moorings estimated SSHA from steric height, bottom pressure, and a non-hydrostatic term derived from ADCP vertical velocity. In two overpasses examined in detail (28 April and 7 May 2023), the SWOT Level-2 KaRIn Low Rate Sea Surface Height Unsmoothed Data Product (L2 LR SSH Unsmoothed,  version C) captured the peak-to-trough height of the leading wave of a mode-1 and a mode-2 packet (6 and 8~cm), whose crest widths were near 1~km. SWOT underestimated the amplitude and broadened the crests of the trailing waves, whose crest widths (0.5--2~km) fell below the effective resolution of the product. Steric height was the largest term in the mode-1 case, and the non-hydrostatic term made its trough about 30\% shallower. Bottom pressure was the largest term in the mode-2 case. For these waves, a steric-height-only reference with a hydrostatic assumption, as used at the California crossover, would misestimate SSHA \cite{Peng2026sub}. These findings demonstrate the potential of SWOT SSHA for characterizing NLIWs in coastal seas, although estimates of higher-order properties, such as wave energy, are subject to limitations arising from the hydrostatic assumption and the representation of the wave's vertical mode structure.

In estuaries, where the WSE decomposition governs the signal, SWOT was compared with English Channel gauges and buoys during storms to within 3--4~km of shore; science-orbit SSH had a mean root mean square error (RMSE) of about 0.9~m (below 0.5~m at stations within about 10~km of SWOT data), and SWH had an RMSE of about 0.88~m \cite{Turki.Frappart.202577}. In the hyper-tidal Severn Estuary, L3 water levels match in~situ data to RMSD 0.137~m overall \cite{Lichtman.Williams.2025,Rong.Bates.2026}. In the Elbe estuary, the standard deviation of differences between SWOT pixel-cloud water levels and a tide gauge is 16~cm, compared with 50~cm for Sentinel-3A, and rises to 26~cm upstream in the tidal river \cite{Fenoglio.Kusche.2026}. In macro-tidal estuaries (St.~Lawrence, Guayas, Komo), accuracy is coarser because the unsmoothed product that delineates the shoreline is noisier; water-surface slope is still useful. 

\subsection{High latitudes}
High latitudes differ from the mid-latitude sites above in four ways that affect validation. First, the first baroclinic Rossby radius of deformation decreases poleward to about 10~km or less \cite{Chelton.deSzoeke.1998}, so eddies and fronts are smaller and closer to the scales where KaRIn noise matters. Second, the Southern Ocean and subpolar seas have frequent high sea states, which raise KaRIn noise (Section~\ref{sec:ssh}). Third, swaths overlap near the turning latitudes of the science orbit, so a site can be sampled several times per cycle (Section~\ref{sec:measurement}). Fourth, many high-latitude coasts are fjords and narrow inlets with large tides, and parts of the ocean are ice covered. Sea ice is treated in Section~\ref{sec:seaice}.

Validation in the open subpolar ocean has relied mainly on tide gauges, gliders, drifters, and ship transects. Off northern British Columbia, daily non-tidal SWOT sea level agrees with two tide gauges to $\sim$5~cm \cite{Han.Klymak.2026}. In the Southern Ocean and in boundary currents, process studies compare SWOT with drifters, gliders, and expendable bathythermograph sections. They resolve fine-scale fronts and eddies that gridded products miss, and they also show the need for robust uncertainty estimates under high sea state \cite{CoadouChaventon.Swart.2025, Carli.Vergara.2025vgb, Tranchant.Phillips.20256k}.

Narrow coastal settings need a different approach, because the SWOT footprint and the tide-gauge site sample different water. A small Arctic fjord (Sugluk Inlet at Salluit) shows the limits of the science orbit in this setting. The reference there is the Canadian Hydrographic Service harmonic tide \emph{prediction} at station~04470, since no observed gauge record is available. Science-orbit Expert Version~D data on passes~492 and~509 reach a correlation of $r=0.90$ with the prediction, but the RMSDs are 0.95 and 0.61~m. The analysis used the ice-free window of 1 August to 31 October in 2023, 2024, and 2025, which gives 12--14 passes per track. The reduced-major-axis (RMA) regression slopes of SWOT against the prediction, which measure amplitude recovery (ideal value 1), are 0.20 and 0.68. The low slope on pass~492 arises because the footprint is dominated by open Hudson Strait water, where the tide is smaller than at Salluit. All values come from the \texttt{ssh\_karin\_2} field, which is height above the ellipsoid with the ocean tide retained. The Version~D anomaly field \texttt{ssha\_karin\_2} was unusable in these coastal granules because of a scale-factor error on fill values. Under the $\sim$21-day science orbit, the main tidal constituents alias to periods of 47--266~days. Three 92-day windows of 21-day sampling cannot separate them by harmonic analysis, so \citeA{Bakhtiari.Stolle.2026} assessed skill by direct comparison in the time domain. High-latitude validation therefore needs attention to sea state, footprint selection, and tidal aliasing, in addition to sea ice.

Taken together, the SSH results are consistently showing good performance of SWOT KaRIn SSH measurements, but they are hard to compare quantitatively. Table~\ref{tab:rms_summary} compiles representative metrics. The studies differ in trend removal, corrections, spatial averaging, and product version. This lack of a common methodology needs future attention and presents an opportunity for a methodological framework. There are obvious gaps. We need robust eddy--internal-wave separation methods, especially for scales below about 50~km, where internal waves, incoherent internal tides, and eddies share similar amplitudes and spatial structures, except for highly nonlinear internal solitary waves that have distinct wave structure. We also need a standard filtering framework and explicit in~situ representation errors across platforms. 

\begin{table}[htbp]
\centering
\scriptsize
\caption{Representative SSH validation metrics from recent SWOT Cal/Val and coastal studies. SSHA: sea surface height anomaly; RMSD: root-mean-square difference; MAD: mean absolute difference.}
\label{tab:rms_summary}
\begin{tabular}{p{2.1cm} p{2.2cm} p{2.4cm} p{2.4cm} p{3.6cm}}
\hline
\textbf{Study} & \textbf{Region} & \textbf{Quantity} & \textbf{Reference} & \textbf{Reported metric} \\
\hline
\citeA{Hay.Bohe.2025} & Bass Strait shelf/coast & KaRIn absolute SSH & GNSS buoys & RMSE 34.8~mm (bias $-10.3$~mm, $\sigma=33.3$~mm) \\
\hline
\citeA{Bonnefond.Laurain.Exertier.Calzas.2026} & Corsica CalVal & KaRIn SSH bias SE (pass~\#001, cyc.\ 002--055, D0) & GNSS swath surface & Mean SE 3.0~mm ($<$2~mm at center, up to 7.3~mm; P.~Bonnefond, unpublished data); cyc.\ 002--038 (published): nadir \#542 bias $-12.1$~mm ($\sigma=23.8$~mm) \\
\hline
\citeA{Wang.Fu.2025} & California Current & SSHA (20--100~km) & Mooring steric height & RMSD 0.56~cm (MAD $0.44\pm0.34$~cm) \\
\hline
\citeA{VegaGimenez.Amores.2025} & Baltic/North Sea & Sea level anomaly & Tide gauges & RMSD 6.1~cm (vs.\ TG); 7.8~cm (vs.\ SCHISM) 
\\

\hline
\citeA{VegaGimenez.Amores.2025} & Gulf of Mexico (hurricane) & Sea level anomaly & Tide gauges  & RMSD 8~cm (CCAR), 7~cm (IMUJ) \\
\hline
\citeA{Hart-Davis.Nielsen.2024} & Complex coastal tides & M2 tide & Tide gauges/model & Open-ocean M2 RMS 1.2~cm; near-coast amp.\ diff.\ $\sim$1.75~cm \\
\hline
\citeA{Han.Klymak.2026} & Pacific coast of Canada & Sea level anomaly & Two tide gauges (non-tidal) & RMSD 4.9--5.1~cm \\
\hline
\citeA{Verger-Miralles.Pascual.2025d0d} & W.\ Mediterranean & Absolute dynamic topography & Glider dynamic height & RMSD 0.62~cm \\
\hline
\citeA{Bendinger2026sub} & New Caledonia & SSHA (total) & Mooring steric height + baroclinic bottom pressure (if available) & RMSD 3.5~cm (MAD $2.7\pm2.1$~cm) \\
 same above & same above & SSHA (semidiurnal internal tide) & same above & RMSD 1.2~cm (MAD $1.0\pm$0.9~cm) \\
\hline
\end{tabular}
\end{table}

\section{Derived surface velocity}
\label{sec:velocity}

Away from the equator, mesoscale surface flow is primarily geostrophic (\ref{app:methods}, Eq.~\ref{eq:geos}). At smaller scales, the internal-wave contribution to SSHA becomes relatively larger and nonlinear dynamics become important; strong ACC eddies require cyclogeostrophic corrections (Eq.~\ref{eq:cyclogeos}) of up to about 20\% \cite{Tranchant.Phillips.20256k}. Pre-launch modeling predicted that small mesoscale processes contribute substantially to eddy energy fluxes resolvable by SWOT \cite{Carli.Renault.2023}. Deriving velocity from SSH amplifies noise. Geostrophic velocity is proportional to the SSH gradient, and taking a gradient multiplies each Fourier component by its wavenumber, so small-scale errors grow relative to large-scale signal. Vorticity and strain, which are second derivatives, amplify the noise further. Centimeter-level SSH errors produce large velocity errors at kilometer grid spacing (Eq.~\ref{eq:noiseprop}), so unsmoothed velocity noise can reach $\mathcal{O}(0.5$~m\,s$^{-1}$), and additional two-dimensional smoothing ($\lambda_c\gtrsim50$~km in many regions) is required \cite{Chelton.Farrar.2022,Chelton.Chelton.2024}. Two strategies mitigate this: local plane- or polynomial-kernel fits that preserve flow anisotropy (the AVISO/DUACS L3 product reports 10--20\% reductions in drifter RMSD), and an adaptive attention-based CNN denoiser, evaluated against U-Net and variational baselines, that removes uncorrelated noise but can retain unbalanced signal, requiring region-specific filtering \cite{aviso_duacs_l3_handbook,Treboutte.Dibarboure.2023,Dibarboure.Anadon.2025,Asdar.Nardelli.2025}. The optimal scale depends on the application: $\sim$26~km in the ACC \cite{Tranchant.Phillips.20256k}, and periods longer than $\sim$6--10~days in the California Current \cite{Tchonang.Fu.2026}.

Across drifter, ADCP, and HFR comparisons (Table~\ref{tab:validation}), SWOT generally reduces RMS differences relative to mapped altimetry by $\sim$30--55\% in early case studies, but the result depends strongly on filtering and removal of high-frequency wave motion. Against surface drifters, SWOT represented the variability of 109 Cape Basin drifters, whereas DUACS reached only 86\% of the observed standard deviation, with the advantage largest above 0.5~m\,s$^{-1}$ \cite{CoadouChaventon.Swart.2025}; in the ACC it agreed with drifters to scales as small as 10~km (Fig.~\ref{fig:focus_drifters} in \ref{app:campaigns}), and in the Balearic Sea it reduced the velocity-magnitude RMSD by 31\% relative to DUACS maps made before SWOT data were added \cite{Tranchant.Phillips.20256k,Verger-Miralles.Pascual.2025d0d}. Against ADCP, SWOT reduced RMSD by 35\% (to 8.9~cm\,s$^{-1}$) across the FaSt-SWOT eddy \cite{Verger-Miralles.Pascual.2025d0d}. In the Labrador Sea, eddy statistics derived from SWOT on its native 2-km grid are consistent with shipboard ADCP observations \cite{deMarez2026Eddies}.

\begin{table}[htbp]
\centering
\scriptsize
\caption{Selected SWOT surface-current validations against in~situ references. LP: low-pass; ITE: intrathermocline eddy; STCC: Subtropical Countercurrent.}
\label{tab:validation}
\begin{tabular}{@{}p{2.4cm}p{2.2cm}p{2.6cm}p{2.1cm}p{3.9cm}@{}}
\hline
Study & Region & In~situ platform(s) & SWOT method & Key metrics (SWOT vs.\ in~situ) \\
\hline
\citeA{Tchonang.Fu.2026} & California Current Cal/Val & Mooring currents (48-h LP) & Geostrophic from SSH (70-km filter) & RMSD 4.9~cm\,s$^{-1}$ for $u_g$ ($r=0.82$) and 4.6~cm\,s$^{-1}$ for $v_g$ ($r=0.90$); high coherence for periods longer than $\sim$6--10~days \\
\citeA{Tranchant.Phillips.20256k} & ACC (FOCUS) & Drogued drifters (1-day LP) & Denoised SSH + kernel; cyclogeostrophy & RMSD 9.4~cm\,s$^{-1}$ (geo) and 8.7~cm\,s$^{-1}$ (cyclo); minimum 7.2~cm\,s$^{-1}$ at $\sim$26~km smoothing \\
\citeA{Verger-Miralles.Pascual.2025d0d} & W.\ Mediterranean ITE & VM-ADCP, SVP-B drifters, glider & Geostrophic from L3 v2.0.1 & ADCP RMSD 8.9~cm\,s$^{-1}$; drifter-speed RMSD 7.4~cm\,s$^{-1}$ \\
\citeA{Zhang.Zhao.2024} & NW Pacific (STCC) & ADCP moorings & Geostrophic from SSH & SLA--steric-height $r=0.89$; no velocity RMSD (near-surface gap, unbalanced contamination) \\
\citeA{CoadouChaventon.Swart.2025} & Cape Basin (QUICCHE) & CARTHE drifters (0.6~m), glider & Geostrophic from L3 v2.0.1 & --- \\
\hline
\end{tabular}
\end{table}

Machine-learning inversion trained on drifter trajectories retrieves total surface velocity from SWOT with roughly half the RMSE of direct geostrophic estimates when validated against independent drifters \cite{Zhou.Xu.2025}. An alternative approach avoids inverting SSH into currents and instead reconstructs the momentum balance directly (Eq.~\ref{eq:mbalance}); using the dense Western Mediterranean drifter releases, \citeA{Demol.Ponte.2026} quantified the useful dynamical signal and noise across the L3 products. 

The limitation in SSHA applies also to the derived velocity. The community still lacks a robust eddy--internal-wave separation, especially below $\sim$50~km, a standard filtering framework, explicit in~situ representation errors, and consistent definitions of ``surface velocity'' across platforms. The S-MODE experiment measured surface velocity across scales, including from airborne instruments \cite{farrar-smode-2025}. Early results show that smoothing below $\sim$30~km yields cleaner fields but damps both noise and signal. Machine-learning denoisers can remove noise: the U-Net filter in the L3 v3.0 product reaches an effective resolution of 15--28~km (22~km on average) \cite{Meis.etal.2026}. These methods risk an untraceable bias from errors in the models used for training and may remove true ocean signal. Deriving accurate velocity from SWOT at the smallest scales remains an open question. Future development should target both improved SWOT algorithms and more accurate ground truth.

\section{Wind and wave products}
\label{sec:windwave}

SWOT KaRIn's two-dimensional interferometric measurements also enable estimates of sea state through significant wave height (SWH) and surface winds. SWH is inferred from the decorrelation between the two interferometric beams \cite{Bohe.Boas.2025}, leveraging the broadened distribution of scattering heights that increases with the presence of surface waves \cite{Peral.Esteban-Fernandez.2015}. This approach enables unique two-dimensional measurements of SWH from space. The SWOT SWH product has been validated against independent airborne, in~situ, and satellite altimeter measurements. Early versions of the SWH product (Version~C) exhibited biases that varied with cross-track distance and sea state; these have since been alleviated in Version~D. \citeA{Ho.Stalin.2025} validated SWOT SWH against seven GPS-buoy records at the California site and against 560 Version~D matchups with coastal NDBC buoys. For Version~D, the NDBC comparison gave a bias of 0.08~m, a centered RMSE of 0.14~m, and a correlation of 0.99. For Version~C, the GPS-buoy comparison gave a bias of $-0.29$~m, a centered RMSE of 0.12~m, and a correlation of 0.99.
For the Version~C (PIC2) product, a global comparison against 44 NDBC buoys reported a bias of 0.11~m and an RMSE of 0.43~m, with errors growing from $\sim$0.25--0.35~m near nadir to $\sim$0.45--0.70~m at the swath edge \cite{Xie.Li.2026}. Given the uniqueness of SWOT's two-dimensional observations, validation has also examined SWOT's ability to capture spatial variability in SWH fields. Two-dimensional comparisons against the airborne MASS lidar reported KaRIn--MASS RMS differences of 14.5~cm \cite{Bohe.Boas.2025}.
Validation using the closely spaced array of GPS buoys at the California site \cite{Ho.Stalin.2025} and estimates of the along-track resolution ($\lambda_p\approx10$~km; \shortciteNP{Xie.Li.2026}) also indicate that SWOT captures spatial variability down to 10~km scales. A residual cross-track and sea-state dependence remains in Version~D, with the largest errors toward the outer swath and in low sea states \cite{Ho.Stalin.2025}. Quantitative skill of \texttt{swh\_karin} against model analyses such as WAVEWATCH~III remains to be completed \cite{AvisoWindWaveHandbook2025}. Alternative SWH retrievals use the volumetric correlation alone \cite{Ren.Dong.2025} or a neural network that combines Level-1B backscatter and image-spectrum parameters with the L2 volumetric correlation \cite{Jiang.Hu.2026}. The neural network reduced the RMSE against ECMWF, which was also its training target, from 0.46~m (L2) to 0.29~m, and against independent HY-2C altimetry from 0.37 to 0.31~m \cite{Jiang.Hu.2026}.

Wind speed is derived from the echo strength. The normalized Ka-band radar cross section depends on wind-driven surface roughness, so the L2 KaRIn products estimate 2-km open-ocean wind speed (not vector) from the backscatter. The SWOT wind speed product has a bias of $-0.25$~m\,s$^{-1}$ and standard deviation 1.00~m\,s$^{-1}$ against ASCAT \cite{Stiles.Dubois.2024}. Another independent study showed that explicit recalibration of the radar cross section retrieves winds with RMSE near 1.5~m\,s$^{-1}$ \cite{Ren.Dong.2024}. A longer science-orbit assessment found biases of $-0.48$ to $-0.96$~m\,s$^{-1}$ and RMSEs of 1.21--1.79~m\,s$^{-1}$ against buoys, best for moderate winds \cite{Dong.Chen.2025}. Under tropical-cyclone conditions, \citeA{Hao2026WindWave} reported an SWH RMSE of 0.45~m and wind-speed RMSE of 1.71~m\,s$^{-1}$ against buoys. These results demonstrated the high quality of SWOT wind speed. However, an obvious limitation is that point matchups mix instrument error with representation error.

\section{Sea ice and the cryosphere}
\label{sec:seaice}

SWOT by design focused on ocean and surface-water science. The early mission phase had no dedicated operational sea-ice product. However, early studies have already shown useful KaRIn returns over sea ice. The encouraging results motivated a growing community effort to use SWOT for cryosphere science. Sea-ice thickness is needed for the polar heat and freshwater budgets. Conventional nadir altimeters have been used to estimate it from the height of the ice above the local water level (freeboard). SWOT now brings significant advancement by adding two-dimensional height maps over the ice pack.

Over sea ice, KaRIn's retrieval quality is controlled by surface-type mixing between open-water leads and rough ice, coherence loss over heterogeneous surfaces, and electromagnetic penetration into snow. All three factors vary with wavelength and snow properties. This complexity makes cross-mission comparison and validation essential \cite{ARMITAGE2021829,Willatt2025KuKaWeddell}.

Published sea-ice validation has relied on near-coincident crossovers and segment-based collocation with ICESat-2, separating lead and floe returns using coincident SAR imagery \cite{Muller2026SWOTICESat2, Kacimi.Kwok.2025}. Arctic-wide SWOT--ICESat-2 matches within 30~minutes ($\sim$550 crossovers) place absolute lead water-level differences near 5~cm and point-by-point standard deviations near 8~cm over all surfaces and 6~cm over leads \cite{Muller2026SWOTICESat2}. That agreement shows KaRIn can track lead level at campaign timescales. The same assessment finds left--right swath differences up to about 50~cm in winter and persistent-ice regions, so crossover calibration remains one of the main bottlenecks for a polar height product even where lead-level skill is high.

Bright, quasi-specular leads exhibit high Ka-band backscatter and lower retrieved heights than surrounding floes. This lead signature enables lead/floe discrimination and offers a pathway to freeboard estimation \cite{Kacimi.Kwok.2025}. Freeboard is an intermediate product: sea-ice freeboard $F$ is the height of snow and ice above the water line, $F = h_i - h_w$,
where $h_i$ is the floe-surface height and $h_w$ is the local lead-referenced water level. Ice thickness is a downstream product that requires hydrostatic conversion with snow depth and density, $H \approx \frac{\rho_w}{\rho_w-\rho_i}F - \frac{\rho_s}{\rho_w-\rho_i}h_s$,
with water, ice, and snow densities $\rho_w$, $\rho_i$, $\rho_s$ and snow depth $h_s$. Ka-band penetration into snow, which depends on ice type and frequency, further separates radar freeboard from lidar total freeboard and reinforces cross-calibration with Ku/C-band radar and laser altimetry \cite{Willatt2025KuKaWeddell}.

Multi-season Arctic retrievals from SWOT L2 KaRIn LR unsmoothed data (usable inner swath 10--45~km; residual tilt filter rejecting passes with $|$left+right tilt sum$|$ $>10$~cm) show that 10-day basin-mean lead SSHA tracks ICESat-2 ($R^2=0.95$, slope $\approx0.91$--$0.92$) \cite{Kacimi.Jaruwatanadilok.Kwok.2026}. Raw KaRIn radar freeboard lies below ICESat-2 total freeboard, and the offset grows with the snow season to about 11~cm in late winter while tracking snow depth ($R=0.99$ and $0.97$ over two growth seasons). This growth is a time-dependent penetration and retracking caveat for multi-season series. Thickness agreement with ICESat-2 (mean difference $2\pm17$~cm) appears only after a linear freeboard-to-total-freeboard adjustment and hydrostatic conversion with snow depth from ICESat-2 and CryoSat-2 freeboard differences. The Antarctic freeboard offset remains untested; Arctic growth-season thickness results apply only within that domain.

SWOT's two-dimensional sampling at $\mathcal{O}(100$--250~m) posting enables mapping of lead geometry and floe-scale gradients. Surface heterogeneity raises the effective noise floor, and quantitative spectral validation over ice remains an important gap. Polar products therefore still need improved crossover calibration and surface classification, scene-dependent penetration and retracking models, and correction of the greater-than-10-cm polar sea-state-bias offset \cite{AVISO2025KaRInL3v2,Muller2026SWOTICESat2}. Table~\ref{tab:seaice_metrics} compiles reported cryosphere metrics.

\begin{table}[htbp]
\centering
\small
\caption{Reported SWOT cryosphere and sea-ice validation metrics from published studies and product documentation.}
\label{tab:seaice_metrics}
\begin{tabular}{@{}p{2.9cm}p{2.9cm}p{7.0cm}@{}}
\hline
Study / product note & Validation reference & Key quantitative results \\
\hline
\citeA{Muller2026SWOTICESat2} & ICESat-2 ATL07 crossovers ($\sim$550; $\le$30~min) + Sentinel-1 & Absolute water-level differences $\sim$5~cm; mean STD $\sim$8~cm (all surfaces), $\sim$6~cm (leads); left--right swath differences up to $\sim$50~cm in winter/persistent ice \\
\citeA{Kacimi.Kwok.2025} & Near-coincident SWOT--ICESat-2 segments & Systematic lead signature (high backscatter, lower heights vs.\ floes) enabling lead/floe discrimination and a freeboard pathway \\
\citeA{Kacimi.Jaruwatanadilok.Kwok.2026} & Arctic ICESat-2 lead SSHA and freeboard (two growth seasons) & 10-day lead SSHA $R^2=0.95$, slope $\approx0.91$--$0.92$; raw radar freeboard below IS-2 total freeboard (offset to $\sim$11~cm late winter); thickness mean difference $2\pm17$~cm only after freeboard adjustment + IS-2/CS-2 snow \\
\citeA{AVISO2025KaRInL3v2} & Product algorithm / QC documentation & Polar/sea-ice lead flagging (250-m L3); known polar SSB offsets ($\gtrsim$10~cm) with extrapolation in ice/leads and stated MIZ limitations \\
\hline
\end{tabular}
\end{table}

\section{Challenges and best practices}
\label{sec:challenges}

As shown in the existing results, different campaigns yield varying validation results quantitatively, while all confirm that KaRIn meets its SSH requirement in the tested regimes. The community consistently identifies the following challenges as limitations in interpreting validated KaRIn SSH. 

\emph{Instrument noise} becomes less of a concern for SSH  \cite{Wang.Fu.2025} but can be amplified in derivatives that are associated with velocity. Errors and noise become obvious in 250-m posting unsmoothed product \cite{Peral.Srinivasan.2024,HuangWang2026Noise}. Because SSH variance is weak below a few tens of kilometers, KaRIn noise and aliased surface-gravity-wave signal flatten the observed spectrum below $\sim$50--70~km \cite{Kachelein.Schofield.2025,Zhang.Callies.2025,HuangWang2026Noise}. There is no robust method to separate noise from signals at small scales. Machine-learning denoisers raise the effective signal-to-noise ratio but can attenuate the real submesoscale signal, so their scale-dependent transfer functions need explicit characterization \cite{Treboutte.Dibarboure.2023,Asdar.Nardelli.2025,Cutolo2025}. 

The band containing scales shorter than about 50~km wavelength is both a leading challenge and an opportunity for SWOT science. Over the open ocean, noise begins to dominate the observed spectrum at these scales \cite{Kachelein.Schofield.2025,Zhang.Callies.2025}, yet SWOT also resolves strong physical signals in SSH, including nonlinear internal waves and energetic submesoscale eddies, with impacts larger than anticipated before the mission \cite{Archer.Fu.2025,Peng2026sub}. Dedicated in~situ campaigns that treat SSH as a core observable remain limited relative to velocity- and SST-focused process studies at these scales. High-resolution models also need further development. For example, in the Kuroshio Extension, SWOT shows stronger submesoscale SSHA gradients than the MITgcm LLC4320 simulation predicts \cite{Archer.Fu.2025}.

\emph{Geophysical corrections} now dominate the residual error budget, especially near coasts. The wet-troposphere correction is degraded by small-scale atmospheric variability and land contamination in humid and coastal environments \cite{Hay.Beardsley.2025}. Residual errors at small scales and short times remain difficult to remove with available techniques \cite{fernandes_role_2021}. Internal-tide models used in the product (e.g., HRET) underestimate the true signal in energetic regions and bias both SSH and derived velocity \cite{Bendinger2026sub}. Corrections constructed from SWOT itself can go beyond conventional atlases based on phase-locked SSHA from nadir altimetry alone \cite{Zhao.Zhao.2024,Tchilibou.Arbic.2024}. Uncertainty-aware regional harmonic analysis can diagnose residual coastal tides and separate spatially coherent tidal error from observation noise \cite{Monahan.Adcock.2025}.

\begin{figure}[ht]
    \centering
    \includegraphics[width=0.5\linewidth]{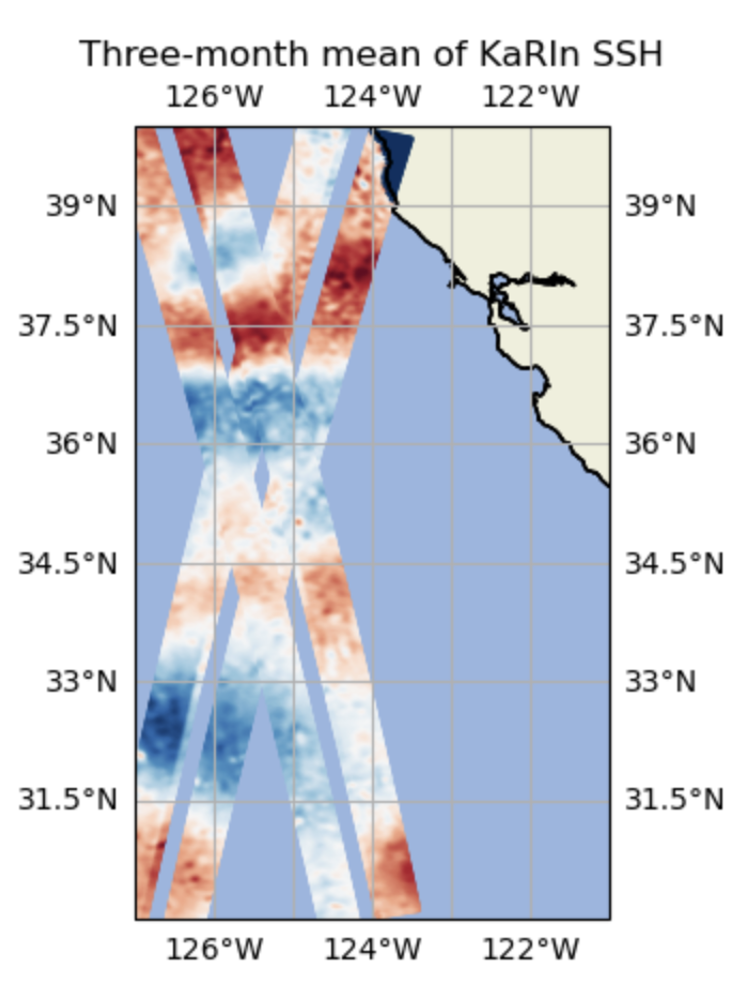}
    \caption{Three-month mean of SWOT KaRIn SSHA during the fast-sampling phase (April--July 2023). Large-scale features reflect ocean circulation; small-scale structures are consistent with residual uncorrected geoid signal.}
    \label{fig:residual_geoid}
\end{figure}

A separate challenge is the reference \emph{mean sea surface} (MSS) and geoid. Products derived from nadir altimetry lack information at scales shorter than $\sim$10--20~km, so residual small-scale geoid features remain in KaRIn SSHA \cite{Wang.Fu.2025,Chen.Jia.2025,Hwang.Yu.2024}. These features resemble submesoscale eddies in instantaneous maps (Fig.~\ref{fig:residual_geoid}). They persist in time and can be potentially recovered by time averaging when enough samples are available. With too few samples, energetic small mesoscale eddies can be mistaken for MSS error.

The 21-day science orbit also leaves temporal gaps that alias fast processes, including submesoscale eddies, tides, and storm responses. A location is sampled only a few times per repeat cycle. Signals that change faster than the sampling interval appear at long, artificial periods; for example, tidal constituents alias to periods of 47--266~days in the Sugluk Inlet case \cite{Bakhtiari.Stolle.2026}. Interpreting these signals requires models together with independent in~situ and remote-sensing data.

At high latitudes, SWOT shows promise for cryosphere applications, but polar surface-type flags remain immature. Robust lead/floe discrimination is needed before consistent freeboard retrieval, and freeboard-to-thickness conversion further depends on snow depth, density, and Ka-band penetration assumptions \cite{Kacimi.Kwok.2025,Kacimi.Jaruwatanadilok.Kwok.2026,Muller2026SWOTICESat2}. Current products therefore need scene-dependent classification and retracking, together with improved crossover calibration.

Based on these challenges and limitations, we recommend a list of best practices in using and validating SWOT data. 

\begin{itemize}
    \item Report product version, posting (e.g., 2-km, 250-m, raster 100-m, point cloud).
    \item Report RMSD and error distributions across spatial and temporal scales, not single metrics.
    \item Separate correlated errors (sea-state noise, geophysical-correction residuals, MSS/geoid error) from random noise.
    \item State the methods used to treat the noise floor and aliased surface-wave signal explicitly below $\sim$50~km.
    \item Characterize the scale-dependent transfer functions of smoothing and denoising to quantify submesoscale signal loss.
    \item Test geophysical corrections (internal tide, wet troposphere, dynamic atmospheric correction) against local observations, especially near coasts.
    \item Use time averaging to check persistent small-scale features for residual geoid signal before interpreting them as ocean dynamics.
    \item Interpret aliased fast processes (tides, submesoscale eddies, storms) together with models and independent in~situ and/or satellite observations.
    \item In polar regions, apply scene-dependent classification and retracking, and state snow and Ka-band penetration assumptions.
    \item Publish reproducible workflows, algorithms, and source data.
\end{itemize}


\section{Synthesis and outlook}
\label{sec:outlook}

Across measured quantities and regimes, the campaigns give consistent promising results. KaRIn meets its primary SSH requirement in the California Cal/Val assessment and performs consistently in several independently validated regimes. At the California site, the processed SWOT--mooring SSH difference is sub-centimeter over 20--100~km. Version D SWH reaches 0.14~m centered RMSE against 560 matchups with coastal NDBC buoys. The native Version~C (PIC2) L2 WindWave product shows 0.43~m RMSE against NDBC buoys (about 0.25--0.35~m near nadir and 0.45--0.70~m at the swath edge). Filtered SWOT velocities improve on mapped altimetry by 30--55\% in the cited regional cases. The studies are equally consistent about where interpretation becomes difficult. Unbalanced motions and underestimated internal tides obscure the balanced signal in energetic regions; the wet-troposphere and dynamic-atmospheric corrections limit accuracy near coasts; residual small-scale geoid error can appear as ocean structure; and the absence of a common processing methodology makes cross-study comparison unreliable. SWOT's instrument precision now exceeds the maturity of the corrections and conventions used to interpret it.

A loosely coordinated, internationally distributed set of field programs, each funded and operated by its own partners but aligned to a common satellite and validation objective, produced a validation record across more oceanic regimes, and on a shorter timeline, than a single national campaign typically could. This model spreads cost and risk, broadens participation, and creates opportunities for early-career scientists. We suggest it as a template for future space missions.

Several opportunities follow directly from the challenges above. Regional MSS estimates can be refined with SWOT 2D maps. Dense GNSS-buoy arrays can help separate instrument and correction errors. Machine-learning filters may mitigate noise. We need to measure their transfer functions, that is, how much signal they retain at each wavelength, so users know which scales in the filtered fields are physical. For that, we need more in~situ campaigns with dense measurements at small scales for rigorous validation of machine-learning filters. Complementing the regional campaigns, assessments based on independent satellite data extend validation globally beyond the campaign sites. These include multi-mission spectral verification of the KaRIn error requirement \cite{Nencioli.Dibarboure.2025}, global statistics of small-scale SSH variance \cite{Zhang.Callies.2025} and of KaRIn noise and its sea-state dependence \cite{HuangWang2026Noise}, wave--current interaction signatures cross-checked against independent satellite wave spectra and wave models \cite{villas-boas-a-b-geophys-res-lett-2025-waves-currents}, and high-latitude fine-scale structures corroborated by satellite SST and ocean color \cite{Jensen.Steur.2025}. Regional ensemble data-assimilation systems likewise use independent SWOT fast-sampling SSH to test whether high-resolution analyses recover the high-frequency variance missed by coarser global products \cite{Raboudi.Sanikommu.2026}. In a western boundary current, assimilating SWOT improves surface eddy geometry but independent subsurface temperature observations remain necessary \cite{Kerry.Roughan.Keating.2026}. These results show SWOT moving toward routine operational use.

SWOT was designed to be a pathfinder mission. Its measurements now enable the study of processes unanticipated at mission design due to its high performance. Extending the mission beyond its planned lifetime, together with sustained in~situ validation, would resolve these longer and rarer signals and directly inform future missions such as the Sentinel-3 Next Generation Topography mission.

\section{Conclusions}
\label{sec:conclusions}

SWOT was demonstrated to meet its designed objective by resolving two-dimensional SSH structure at an unprecedented fidelity. Over the first three years, community campaigns report KaRIn performance consistent with this result in several independently validated regimes. Accuracy still depends on regime, product, and processing. Geophysical corrections limit coastal accuracy. Unbalanced motions and internal-tide residuals limit energetic regimes. Residual small-scale geoid error limits the smallest resolvable scales. Surface type classification especially over sea ice zones in high latitude still needs further development. Continued in~situ validation, sustained satellite coverage, and a common processing methodology for cross-study comparison are needed. The Adopt-A-Crossover model aligned independently funded regional campaigns to a common satellite and validation objective. We offer it as a template for validating future wide-swath missions.

\section*{Open Research}

The SWOT Level-2 KaRIn Low Rate Sea Surface Height product \cite{podaac_swot_l2_lr_ssh_2p0}, the Level-2 Nadir Altimeter Geophysical Data Record \cite{podaac_swot_nalt_gdr_2p0}, the Operational Geophysical Data Record \cite{podaac_swot_nalt_ogdr_1p0}, and the Interim Geophysical Data Record \cite{podaac_swot_nalt_igdr_1p0} are publicly available from the NASA PO.DAAC (https://podaac.jpl.nasa.gov).

In~situ, airborne, and model data from the regional campaigns are available from the repositories cited here; further access details are given in \ref{app:campaigns}.

California Mission Cal/Val mooring, shipboard CTD, and glider data are available from the NASA PO.DAAC \cite{SWOT.CalVal.2025.MOOR1,SWOT.CalVal.2025.MOOR2,SWOT.CalVal.2025.MOOR3,SWOT.CalVal.2025.SPBD1,SWOT.CalVal.2025.GLDR1}. SWOT-NL Cal/Val mooring data are archived by \citeA{Cyr.2026.SWOTNL.data}. MAB-SWOT CPIES data are available on Zenodo \cite{Wang.Andres.2025.CPIES.data}, and MAB-SWOT Spray glider observations are available from http://spraydata.ucsd.edu \cite{Todd.Owens.2016.data,Todd.2024.MABSWOT.data}. Water-level and wave data from the St.~Lawrence Estuary and Saguenay Fjord are archived by \citeA{matte_dataset_2026}. FaSt-SWOT in~situ data are archived by \citeA{VergerMiralles.etal.2025.data}, model simulations of a small mesoscale intrathermocline eddy by \citeA{Mourre.etal.2026.model.data}, and Mediterranean drifter trajectories from FaSt-SWOT, BioSWOT-Med, and C-SWOT-2023 by \citeA{Demol.2023.drifters.data}. SWOT-UK lidar data are archived by \citeA{Bates.Neal.2026.lidar.data}, and water-level data from the Bristol Channel and Severn Estuary by \citeA{Lichtman.etal.2024.waterlevel.data}. The SWOT-derived topography of the Elbe estuary is archived by \citeA{Sun.2026.Elbe.topo.data}. Cape Basin (QUICCHE) mooring velocity, temperature, and salinity data are archived by \citeA{Sampson.Beal.2026.mooring.data}. Australian Northwest Shelf (Browse Basin) mooring data are archived by \citeA{Edge.2026.BrowseBasin.data}. SWOTALIS mooring data are archived by \citeA{Bendinger.etal.2026.mooring.data}. SURVOSTRAL XBT data are available from SISMER \cite{MorrowGreiner.1992.SURVOSTRAL}.

\acknowledgments

We express our gratitude to the SWOT team for their instrumental role in the successful execution of this mission.

L.~M.~Beal acknowledges NSF grant 2148676 (QUICCHE). SWOT-UK was funded by the UK Natural Environment Research Council and the UK Space Agency under grant numbers NE/V009168/1 (NOC), NE/V009125/1 (University of Bristol), and NE/V009109/1 (Bangor University). P.~Bonnefond's work was made possible by the financial support of the Centre National d'Etudes Spatiales (CNES), the Centre National de la Recherche Scientifique (CNRS), and the French Ministry of Research. N.~P.~Foukal and D.~Chaal were supported by the National Science Foundation (US) grant OCE-2123128. S.~T.~Gille acknowledges support from the SWOT Science Team (NASA award 80NSSC24K1657). P.~Matte acknowledges the Canadian Space Agency (grant nos.\ 19SUSWEC and 21SUESPVSW). A.~F.~Thompson was supported by NASA award 80NSSC24K1653.

Claude Opus 5.5 (Anthropic) was used to fact-check the quantitative metrics and polish the language of the manuscript.

\section*{Conflict of Interest}
The authors declare no conflicts of interest relevant to this study.

\bibliography{references}

\appendix

\section{Data products, observability, and validation metrics}
\label{app:methods}

\subsection{SWOT SSH products}

The current KaRIn working product is Version~D (PGD0 reprocessing for cycles $\le$32; PID0 forward processing from cycle 33). Results from earlier versions are used in some published results. The products mentioned in this paper have three levels. L2 products give geophysical SSH from KaRIn across the swath and from the nadir altimeter along track. L3 products harmonize and cross-calibrate the L2 inputs within a multi-mission framework. L4 products are cross-calibrated, gap-filled maps. Errors are somewhat shared among different product levels but not uniformly. Errors also have different spatial scales. For that reason, we recommend scale-aware validation. To diagnose regional error, we recommend including the L2 Expert product as a baseline, which keeps the diagnostic fields and flags, together with the nadir GDR. Table~\ref{tab:swot_ssh_summary} summarizes the publicly distributed products most relevant to regional validation.

\begin{table}[t]
\centering
\caption{Publicly distributed SWOT SSH products most relevant for ocean regional validation.}
\label{tab:swot_ssh_summary}
\renewcommand{\arraystretch}{1.15}
\small
\begin{tabular}{p{1.2cm} p{3.2cm} p{2.5cm} p{3.0cm} p{4.0cm}}
\hline
\textbf{Level} & \textbf{Product (typical provider)} & \textbf{Sampling / grid} & \textbf{Corrections \& diagnostics} & \textbf{Validation-relevant use cases} \\
\hline
L2 & KaRIn LR SSH Basic / Expert / WindWave (PO.DAAC/AVISO) & Per pass; fixed 2~km$\times$2~km grid & Standard range/atmospheric and geophysical corrections; Expert retains expanded diagnostics/flags; crossover correction not applied & Core regional Cal/Val data set; Expert recommended for uncertainty attribution and QC flags \\
L2 & KaRIn LR SSH Unsmoothed (PO.DAAC/CNES) & Per pass; native $\sim$250~m posting; larger noise & Same correction philosophy; higher noise at fine scales; correlated-error signatures preserved & Scale-dependent validation; testing denoisers; diagnosing cross-track error structures \\
L2 & Nadir altimeter SSHA (IGDR/OGDR/GDR; PO.DAAC/CNES) & Along-track; 1~Hz $\sim$6~km and 20~Hz $\sim$300~m & Mature nadir-altimetry corrections and QC & Reference for cross-calibration and crossovers \\
L3 & DUACS/AVISO SWOT sea level (KaRIn+nadir) & Harmonized variables (2~km and unsmoothed, pass-based) & Cross-calibration and harmonization for multi-mission consistency & Multi-mission intercomparison; inputs for gridded mapping and assimilation \\
L4 & SSALTO/DUACS experimental maps with SWOT (AVISO/CMEMS) & Daily gridded fields; global 1/8$^\circ$ (MIOST) and regional (4DVar) & Mapped SLA/ADT and geostrophic velocity from SWOT+constellation & Validation of mapping skill; regional current validation against HF radar/drifters \\
\hline
\end{tabular}
\end{table}

\subsection{Observability relations}

Interpreting regional SSH builds on the hydrostatic balance integrated from the seabed $z=-H$ to the free surface $z=\eta$. For small anomalies about a reference state,
\begin{equation}
    p_b' = p_a' + \rho_0 g\,\eta' + g\int_{-H}^{0} \rho'(z)\,dz,
    \label{eq:ssh_hydro_start}
\end{equation}
which rearranges as a surface-height partition
\begin{equation}
    \eta'_{\mathrm{total}}
    =
    \underbrace{\frac{p_b'}{\rho_0 g}}_{\eta'_B\ \text{(bottom pressure)}}
    +
    \underbrace{\left(-\frac{p_a'}{\rho_0 g}\right)}_{\eta'_{\mathrm{IB}}\ \text{(inverse barometer)}}
    + \underbrace{\left(-\int_{-H}^{0}\frac{\rho'(z)}{\rho_0}\,dz\right)}_{\eta'_{\mathrm{st}}\ \text{(steric height)}} ,
    \label{eq:ssh_hydro_budget}
\end{equation}
where $p_b'$ is the seabed pressure anomaly, $p_a'$ the surface atmospheric pressure anomaly, and $\rho'$ the density anomaly from temperature and salinity. It has been rigorously demonstrated that the equation can be closed within centimeter level of accuracy from in~situ measurements \cite{Wang.Stalin.2022}. Total surface height can be measured directly by GNSS buoys, tide gauges, and airborne lidars. Bottom-pressure recorders measure $\eta'_B$, barometers give $\eta'_{\mathrm{IB}}$, and CTD profiles from moorings, and gliders give $\eta'_{\mathrm{st}}$ over the sampled depth range. Not all campaigns deploy all necessary instruments for the full equation, so each observing system targets the dominant term and timescale. A hydrostatic balance is not appropriate where vertical accelerations are appreciable and the non-hydrostatic contribution to sea surface height must be included in Equation~\ref{eq:ssh_hydro_budget} \cite{Peng2026sub}. In nearshore and shallow water the balance is more usefully expressed as contributions to the observed water surface elevation,
\begin{equation}
\label{eq:coastalH}
\mathrm{WSE} = h_{\mathrm{tide}} + h_{\mathrm{surge}} + h_{\mathrm{waves}} + h_{\mathrm{discharge}} + h_{\mathrm{baroclinic}} ,
\end{equation}
with barotropic and internal tides, wind- and pressure-driven surge, wind waves, and river discharge terms. Tide gauges and GNSS-IR stations measure WSE directly, while models or separate measurements are needed to attribute it to the individual terms. Equations~(\ref{eq:ssh_hydro_start})--(\ref{eq:coastalH}) therefore show which in~situ platform constrains which term. These simple dynamic principles guided the design of each campaign's observing system.

\subsection{Surface velocity from SSH}

Away from the equator the leading-order balanced flow is geostrophic,
\begin{equation}
u_g = -\frac{g}{f}\frac{\partial \eta}{\partial y},\qquad
v_g = \frac{g}{f}\frac{\partial \eta}{\partial x},
\label{eq:geos}
\end{equation}
with $f$ the Coriolis parameter. For strongly rotating axisymmetric eddies the cyclogeostrophic (gradient-wind) balance applies,
\begin{equation}
f v + \frac{v^2}{R}=g\,\frac{\partial \eta}{\partial n},
\label{eq:cyclogeos}
\end{equation}
where $v$ is the along-stream velocity, $R$ the radius of curvature, and $n$ the cross-flow direction. A centered finite difference of uncorrelated SSH noise with standard deviation $\sigma_\eta$ and grid spacing $\Delta$ yields velocity noise
\begin{equation}
\sigma_{u_g}\sim \frac{g}{|f|}\frac{\sigma_\eta}{\sqrt{2}\,\Delta},
\label{eq:noiseprop}
\end{equation}
so centimeter-level SSH errors can produce large velocity errors at tens of kilometers \cite{Chelton.Farrar.2022}. The same effect appears in wavenumber space. For an SSH error spectrum $E_\eta(k)$, with $k$ in cycles per unit length, the geostrophic velocity error spectrum is
\begin{equation}
E_{u}(k) = \left(\frac{g}{f}\right)^2 (2\pi k)^2\,E_\eta(k),
\label{eq:noisespec}
\end{equation}
so a white SSH noise floor becomes a velocity noise spectrum that rises as $k^2$. Vorticity and strain add another factor of $(2\pi k)^2$. This is why SSH noise that is small at 10~km scales still dominates derived velocity and vorticity at those scales unless the field is smoothed. An alternative avoids inverting SSH into currents and works at the momentum balance,
\begin{equation}
\frac{\partial u}{\partial t} + (\mathbf{u}\cdot\nabla)u - f v = -g\frac{\partial \eta}{\partial x} + \mathcal{T}_x,\qquad
\frac{\partial v}{\partial t} + (\mathbf{u}\cdot\nabla)v + f u = -g\frac{\partial \eta}{\partial y} + \mathcal{T}_y,
\label{eq:mbalance}
\end{equation}
where $(\mathcal{T}_x,\mathcal{T}_y)$ is the turbulent-stress divergence; drifters give natural access to all terms on the left-hand side \cite{Demol.Rascle.2025, Demol.Ponte.2026}.

Unbalanced motions follow a different relation. Consider a linear inertia-gravity wave with frequency $\omega$, where $|f|<\omega<N$ and $N$ is the buoyancy frequency, and horizontal wavevector $(k_x,k_y)$ in radians per unit length, with magnitude $2\pi\kappa$ for $\kappa$ in cycles per unit length. For a plane wave proportional to $e^{i(k_x x+k_y y-\omega t)}$ and surface pressure anomaly $\rho_0 g\eta$, the linear f-plane momentum equations give the velocity polarization relations
\begin{equation}
\hat u = g\,\frac{\omega k_x + i f k_y}{\omega^2-f^2}\,\hat\eta,\qquad
\hat v = g\,\frac{\omega k_y - i f k_x}{\omega^2-f^2}\,\hat\eta,
\label{eq:polvel}
\end{equation}
where hats denote complex amplitudes. These follow from the polarization relations of internal waves \cite<e.g.,>{Polzin.Lvov.2011}. Summing $|\hat u|^2+|\hat v|^2$ gives the horizontal kinetic energy spectrum in terms of the SSH spectrum,
\begin{equation}
E_u(\kappa,\omega)+E_v(\kappa,\omega) = g^2\,(2\pi\kappa)^2\,\frac{\omega^2+f^2}{\left(\omega^2-f^2\right)^2}\,E_\eta(\kappa,\omega).
\label{eq:polarization}
\end{equation}
Formally setting $\omega=0$ recovers the total geostrophic kinetic energy $(g/f)^2(2\pi\kappa)^2E_\eta$, the two-component form of Eq.~(\ref{eq:noisespec}). For the same SSH spectrum, inertia-gravity waves with $\omega>\sqrt{3}\,|f|$ carry less horizontal kinetic energy than geostrophic flow, so geostrophic velocity computed from wave-dominated SSH overestimates the surface current at those frequencies.

\subsection{Validation metrics for linear and irregular sampling}

The mission requirement is written as a wavenumber spectrum. For a linear array, the difference $\delta(x)=\eta_{\mathrm{SWOT}}(x)-\eta_{\mathrm{in\,situ}}(x)$ is sampled along a line, and its spectrum $E_\delta(k)$ can be compared directly with the requirement $E(k)$ in Section~\ref{sec:framework}. The difference spectrum contains errors from both systems. If the two error sources are uncorrelated, it bounds the SWOT error from above.

Irregularly placed instruments cannot give a spectrum directly, instead we can use the second-order structure function of the difference,
\begin{equation}
D_\delta(r) = \left\langle \left[\delta(\mathbf{x}+\mathbf{r})-\delta(\mathbf{x})\right]^2 \right\rangle ,
\label{eq:structfun}
\end{equation}
where the average is over all pairs separated by $r=|\mathbf{r}|$. For a statistically homogeneous and isotropic field, or for pairs taken along one direction, it is related to the one-dimensional spectrum by
\begin{equation}
D_\delta(r) = 2\int_0^\infty \left[1-\cos(2\pi k r)\right] E_\delta(k)\,dk ,
\label{eq:sf_spectrum}
\end{equation}
so a requirement stated as a spectrum can be converted into an expected structure function and compared at the separations the instruments provide. For two instruments $i$ and $j$, the double difference
\begin{equation}
\delta_{ij} = \left(\eta_{\mathrm{SWOT}}-\eta_{\mathrm{in\,situ}}\right)_i - \left(\eta_{\mathrm{SWOT}}-\eta_{\mathrm{in\,situ}}\right)_j
\label{eq:doublediff}
\end{equation}
removes any error common to both sites, such as an absolute bias or a long-wavelength orbit error. If the remaining errors at the two sites are uncorrelated with standard deviation $\sigma$, the variance of $\delta_{ij}$ is $2\sigma^2$ at every separation. Growth of this variance with separation therefore shows the spatially correlated part of the error. The mean of $\delta_{ij}^2$ over all pairs at separation $r$ is the structure function $D_\delta(r)$ in Eq.~(\ref{eq:structfun}), so the two metrics measure the same quantity. The SSH difference between two points is also linked to velocity: by Eq.~(\ref{eq:geos}), 
\begin{equation}
v_\perp \approx \frac{g}{f}\,\frac{\eta_j-\eta_i}{r_{ij}} ,
\label{eq:pairvel}
\end{equation}
An SSH error at separation $r_{ij}$ maps directly to an error in the cross-line velocity.

\section{Regional campaign descriptions}
\label{app:campaigns}

This appendix describes the campaigns listed in Table~\ref{tab:campaigns}, grouped by the regional identifiers used there. Each subsection provides the objective, the location and timing, the instruments, and the main validation results for each campaign. They differ in length because several campaigns are still analyzing their data; for these we describe the observing system and point to the dataset or the manuscript in preparation.

\subsection{Group A: open-ocean and eastern-boundary Cal/Val}

\subsubsection*{A1. Mission CalVal (California Current)}
\begin{figure}[ht]
    \centering
    \includegraphics[width=0.9\linewidth]{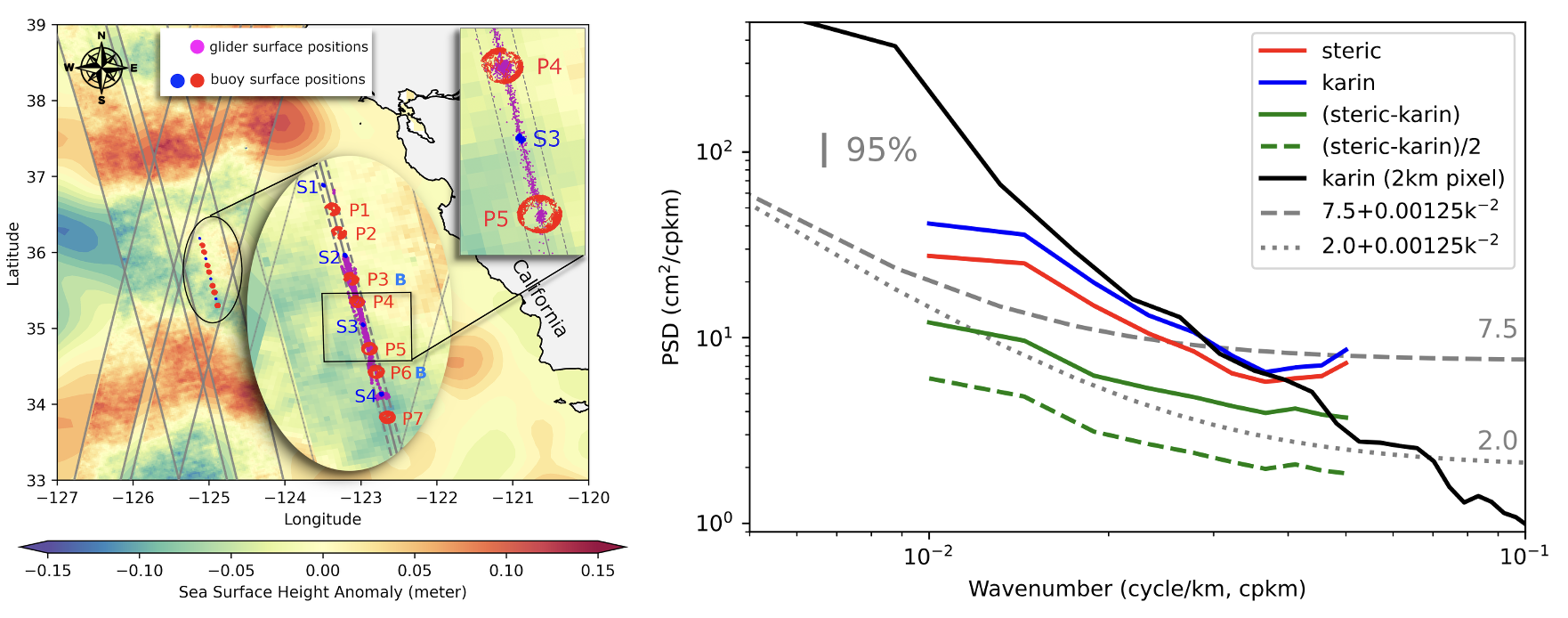}
    \caption{Instrumentation of the Mission Cal/Val campaign in the California Current. Eleven moorings were deployed, including four surface (S; blue) and seven profiling (P; red). Surface moorings carried Wirewalker profilers (upper 500~m) and deep CTDs, with S2 also measuring velocity by ADCP; profiling moorings carried Prawlers sampling the upper 400--500~m, with P3 and P6 also carrying barometers. Reproduced from \citeA{Wang.Fu.2025}, CC BY 4.0.}
    \label{fig:mission_calval}
\end{figure}

The SWOT oceanographic validation campaign was conducted approximately 300~km west of Monterey, California, at a crossover but in the swath center of a descending swath. Its purpose was to establish a high-precision ground-truth observing system to validate KaRIn SSH at wavelengths below 100~km, where signal variance is weak ($\sim$1~cm$^2$), during the Cal/Val phase from 30 March to 10 July 2023, when the 1-day orbit provided twice-daily sampling at the crossover. The core instrumentation was a linear array of 11 profiling moorings spaced nominally 10~km apart, designed to support the wavenumber-spectrum calculation that defines the mission requirement (Fig.~\ref{fig:mission_calval}). Seven ``P'' moorings used Prawler profilers and four ``S'' moorings used Wirewalkers; both are wave-powered platforms providing the vertical resolution needed to estimate SHA to sub-centimeter accuracy. The moorings stood in about 4,500~m of water, were deployed from February to October 2023, and collected 17,810 Prawler and 34,253 Wirewalker profiles of the upper 500~m \cite{Wang.Fu.2025}. The array was supplemented by Current-, Pressure-, and Inverted Echo Sounders (C-PIES), barometers, and ADCPs on the S2 mooring. Eleven gliders (nine from S-MODE) and seven experimental surface GNSS receivers were also deployed \cite{Wang.Fu.2025}. \citeA{Ho.Stalin.2025} used the GNSS buoys to validate SWOT SWH. The GNSS receivers and ADCPs were contributed in kind by a NOPP project \cite{buijsman-nopp}. The comparison used the L2 LR SSH product (version 2.0) and gave 1,440 data pairs from 166 snapshots. Over 20--100~km, the SWOT--mooring difference spectrum was at least a factor of two below the requirement. If half of the residual variance is assigned to the in~situ system, the KaRIn margin is about a factor of four. Colocated SWOT SSHA and mooring SHA had a time correlation of $0.8\pm0.06$ and an RMSD of 0.56~cm \cite{Wang.Fu.2025}. Against a moored current-meter array at the same site (1 April to 4 July 2023), SWOT geostrophic velocity from SSH low-pass filtered at 70~km explained up to 80\% of the meridional and 43\% of the zonal velocity variance, compared with 63\% and 15\% for DUACS \cite{Tchonang.Fu.2026}. Mooring \cite{SWOT.CalVal.2025.MOOR1,SWOT.CalVal.2025.MOOR2,SWOT.CalVal.2025.MOOR3}, shipboard CTD \cite{SWOT.CalVal.2025.SPBD1}, and glider \cite{SWOT.CalVal.2025.GLDR1} data from this campaign are available from the NASA PO.DAAC.

\subsubsection*{A2. S-MODE IOP2}
\begin{figure}[ht]
    \centering
    \includegraphics[width=0.5\linewidth]{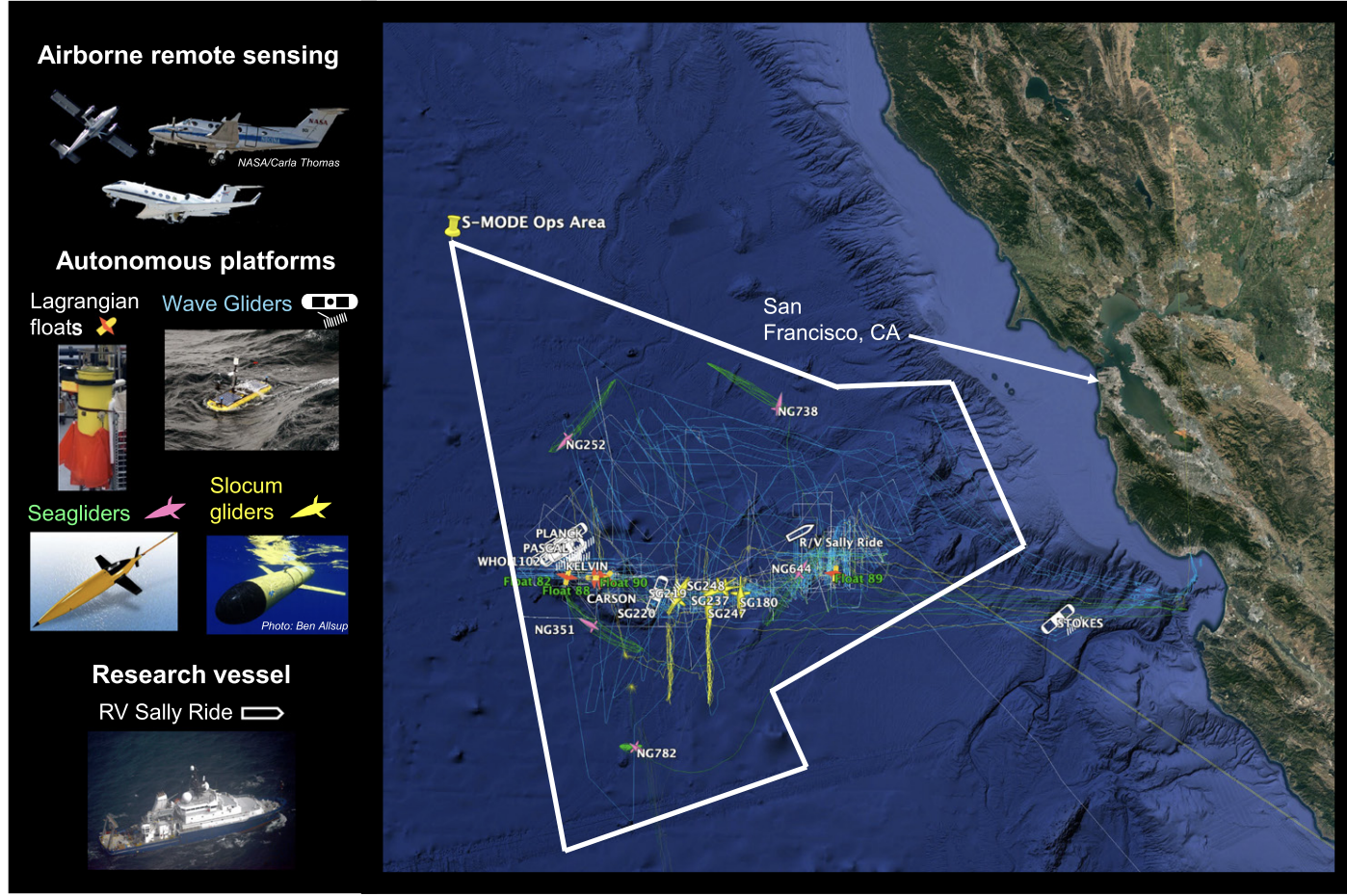}
    \caption{Instrumentation of S-MODE IOP2. Reproduced from \citeA{farrar-smode-2025}, Bull. Amer. Meteor. Soc. \copyright~American Meteorological Society. Used with permission.}
    \label{fig:smode}
\end{figure}

The Sub-Mesoscale Ocean Dynamics Experiment (S-MODE) Intensive Operations Period~2 was a NASA Earth Ventures Suborbital investigation from 9 April to 2 May 2023, about 100--300~km west of San Francisco (Fig.~\ref{fig:smode}). Its objective was to test whether frontogenesis and kilometer-scale instabilities contribute substantially to the vertical exchange of heat, nutrients, and carbon. Although not SWOT-focused, it was timed to overlap the fast-sampling phase, enabling cross-validation of SWOT topography against S-MODE surface currents and winds; nine of its gliders later relocated to the Mission CalVal site. A decentralized virtual control center coordinated three aircraft (DopplerScatt currents and winds, MOSES infrared SST, MASS lidar, PRISM ocean color), the R/V Sally Ride, 138 surface drifters, 10 profiling APEX floats, four Lagrangian floats, nine Wave Gliders, and 11 underwater gliders. The campaign tracked a submesoscale cyclone for about two weeks and documented wind-speed modulation across fronts. These data provided a benchmark for submesoscale-resolving models \cite{farrar-smode-2025}.

\subsubsection*{A3/A4. SWOT-NL (Newfoundland and Labrador)}
\begin{figure}[ht]
    \centering
    \includegraphics[width=0.5\linewidth]{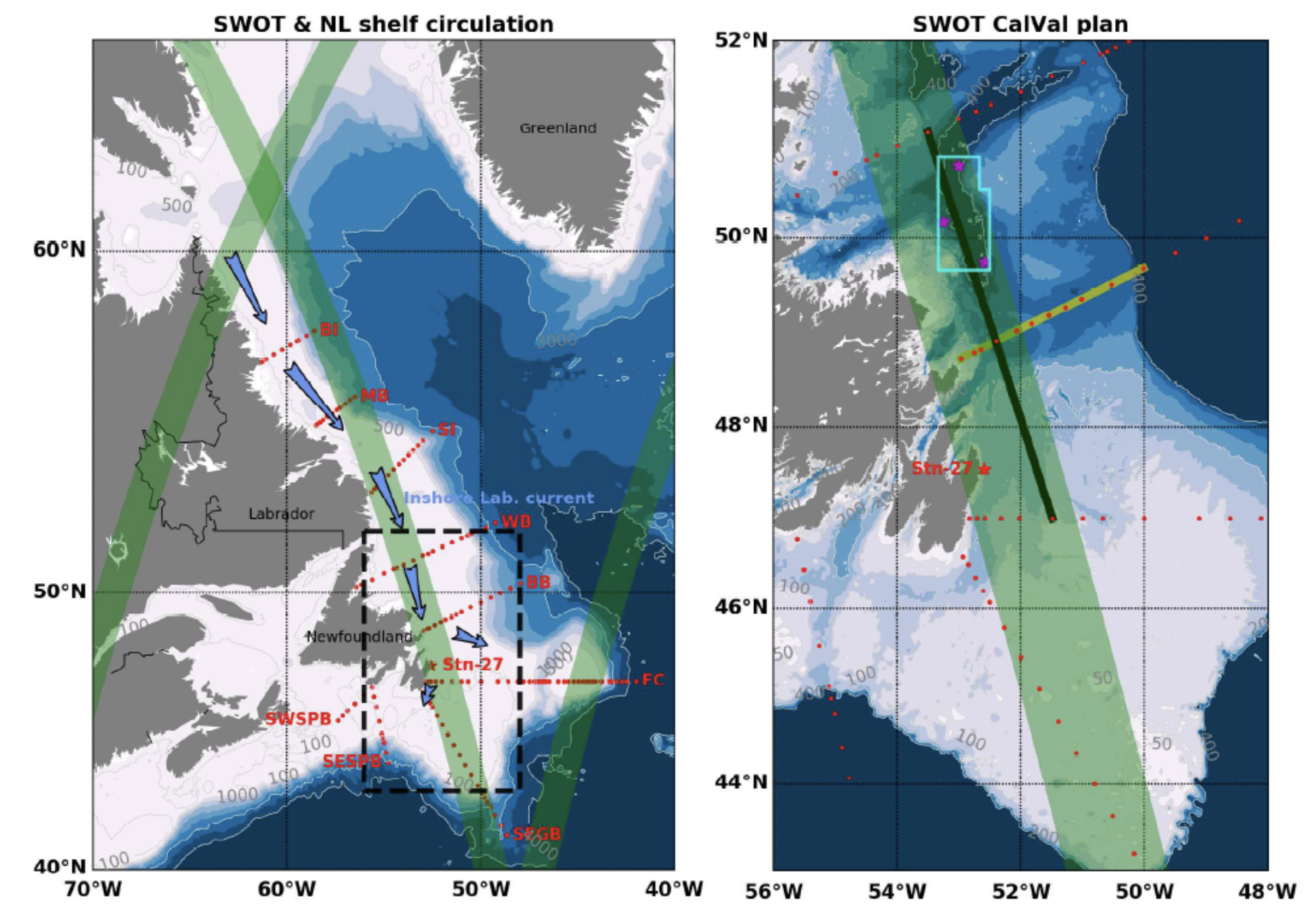}
    \caption{Observational plan over the Newfoundland Shelf during the Cal/Val phase. SWOT daily swaths ($\sim$120~km wide) are shown in green; moorings (purple stars) lie in the Funk Island Deep closure (cyan), with the glider section (yellow), AZMP stations (red dots), and Station~27 (red star).}
    \label{fig:newfoundland}
\end{figure}

The SWOT-NL campaigns targeted the Newfoundland Shelf and Labrador Sea, combining moorings, gliders, and ADCPs to validate SWOT in a subpolar boundary-current system and to capture fine-scale variability associated with the Labrador Current, mesoscale eddies, and freshwater pathways (Fig.~\ref{fig:newfoundland}). Three moorings measuring currents and hydrography were deployed in the Funk Island Deep closure for the Cal/Val phase, with a cross-swath glider section along a hydrographic line, complemented by the Atlantic Zone Monitoring Program and a profiling meteorological buoy at Station~27. The three Cal/Val moorings (SWOT1--SWOT3) operated from 27 October 2022 to 7 October 2023 with ADCPs at a nominal depth of 75~m; their data are archived by \citeA{Cyr.2026.SWOTNL.data}. The science phase expanded the array to five moorings and 49 drifters.

\subsubsection*{A5. Northeast Pacific CalVal}
\begin{figure}[ht]
    \centering
    \includegraphics[width=0.8\textwidth]{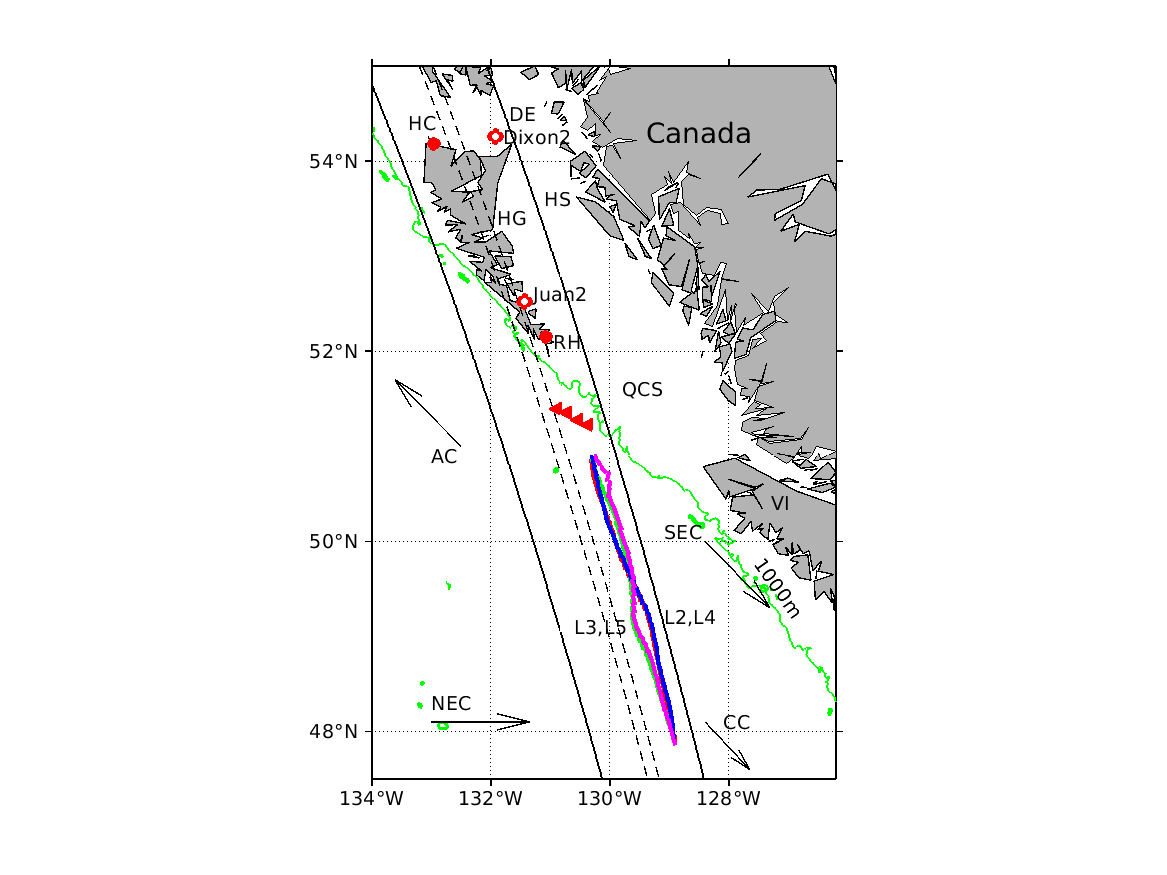}
    \caption{SWOT Cal/Val area in the Northeast Pacific off Canada. The swath is shown with solid (dashed) lines for outer (inner) edges; glider tracks (L2--L5), tide gauges, moorings (open circles), and drifter release sites (triangles) are indicated. Adapted and extended from \citeA{Han.Klymak.2026}, CC BY-NC 4.0. Used with permission.}
    \label{fig:nepacific}
\end{figure}

Conducted from April to July 2023 off Canada's west coast under SWOT pass~26 and led by Fisheries and Oceans Canada, this campaign validated SWOT SSH in the North Pacific eastern boundary current system (Fig.~\ref{fig:nepacific}). It combined coastal tide gauges, gliders for steric height, drifters, and moored current meters. Gliders occupied four along-swath sections (L2--L5), each about 370~km long, between 24 May and 7 July 2023, diving to 1000~m; hourly sea level came from the Rose Harbor and Henslung Cove tide gauges \cite{Han.Klymak.2026}. Daily L3 Expert non-tidal sea level matched two coastal tide gauges to about 5~cm, about half the RMSD of nadir-only DUACS L4. SWOT heights differed from glider steric height by 1.4--1.7~cm RMS. The along-swath spectral slope agreed with glider steric height down to 30~km, and possibly 15~km, with slopes close to the surface quasigeostrophic prediction; internal-tide aliasing limited validation at the finest scales \cite{Han.Klymak.2026}. The same pass also sampled a California Undercurrent eddy, described with SWOT and glider data by \citeA{Berden.Klymak.2026}. In L3 Expert v2.0.1 on this pass, the nadir-altimeter heights ran about 3~cm above KaRIn with a 41\% difference in slope, so that study used KaRIn heights alone.

\subsubsection*{A6. Middle Atlantic Bight (MAB-SWOT)}
\begin{figure}[ht]
    \centering
    \includegraphics[width=0.8\textwidth]{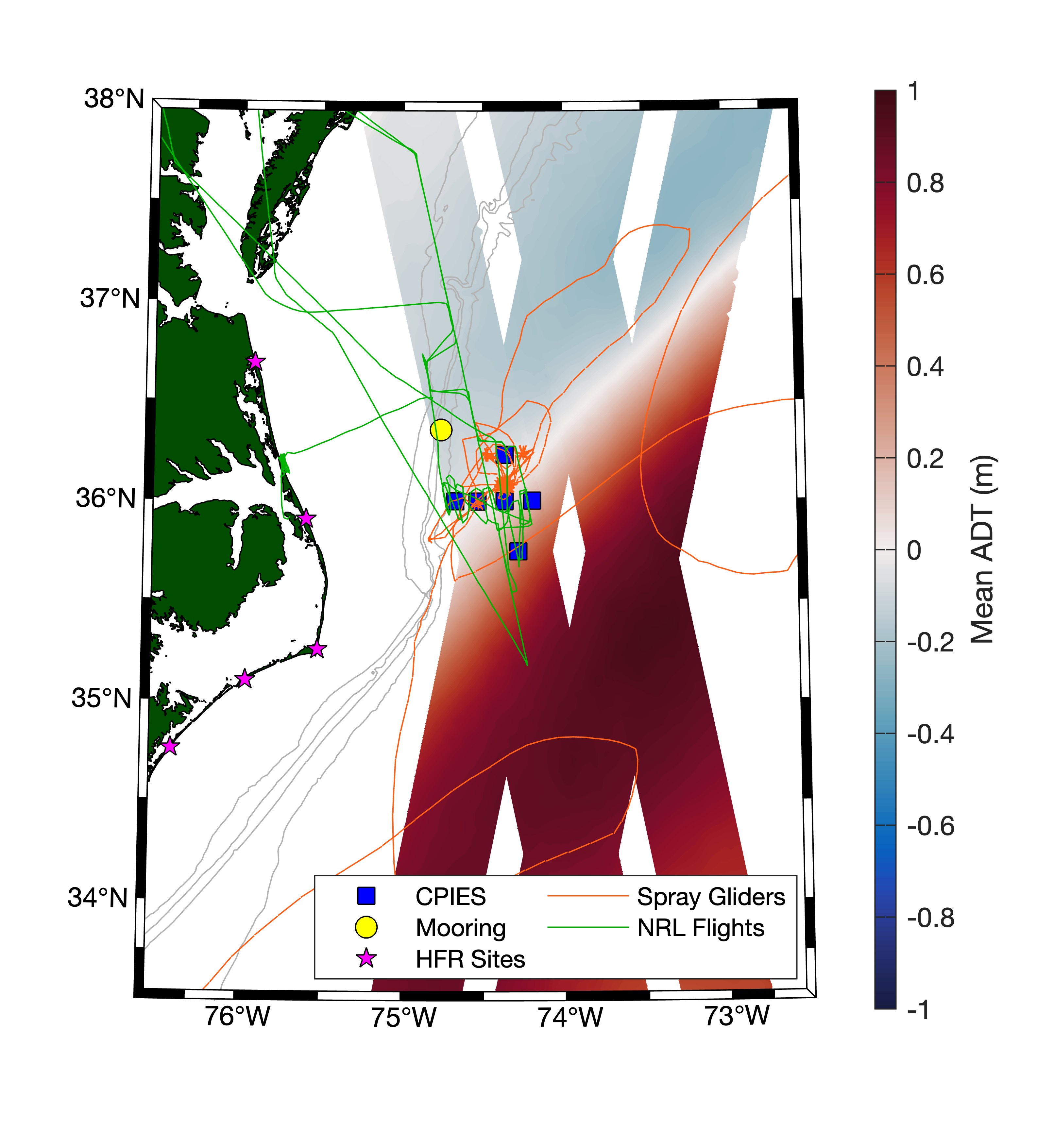}
    \caption{Sampling under the US East Coast crossover during the 29 March--10 July 2023 CalVal period. Mean ADT from SWOT passes~9 and 22 during the CalVal period is shown using the L3\_LR\_SSH\_Basic product from AVISO \cite{AVISO.2024.L3.LR.Basic}; the strong ADT gradient marks the Gulf Stream north wall as it leaves the continental margin at Cape Hatteras. Locations of fixed and mobile sampling are overlaid. The 50-, 100-, 200-, and 1000-m bathymetric contours are shown in gray.}
    \label{fig:MABSWOT_map}
\end{figure}

SWOT passes~9 and 22 formed a crossover just seaward of the southern Middle Atlantic Bight (MAB) continental shelf near Cape Hatteras, NC (Fig.~\ref{fig:MABSWOT_map}). The western portion of the crossover coincided with the Gulf Stream front immediately after its separation from the continental margin and was the focus of an observational campaign during the CalVal period (MAB-SWOT).

An array of six current and pressure sensor equipped inverted echo sounders \cite<CPIESs;>{Andres.etal.2020} was deployed in January 2023 to span the Gulf Stream front (Fig.~\ref{fig:MABSWOT_map}, blue squares); all but the southernmost CPIES were recovered by March 2025 \cite{Wang.Andres.2025.CPIES.report}. Four Spray underwater gliders \cite{Sherman.etal.2001,Rudnick.etal.2016} equipped with CTDs and Doppler current profilers \cite{Todd.etal.2017} sampled within and around the CPIES array during the 3-month CalVal period (Fig.~\ref{fig:MABSWOT_map}, orange). The glider and CPIES sampling were designed to measure both steric height and full-depth currents beneath the SWOT crossover. One or more gliders operated in virtual mooring mode at the center of a 30-km triangle of CPIESs, providing absolute current measurements and detailed water properties within the upper 1000~m of the water column to complement the CPIES full-depth travel time and near-bottom current and pressure measurements. Future analyses will combine these observations to separate the geostrophic and ageostrophic motions that influence the sea surface topography measured by SWOT.

Descending SWOT pass~22 also crossed the continental shelf break at the southern end of the MAB (Fig.~\ref{fig:MABSWOT_map}). This area has a southward-flowing shelfbreak frontal jet that turns offshore as it meets the much stronger opposing flow of the Gulf Stream near Cape Hatteras \cite[and references therein]{Todd.2020}. To validate SWOT-based velocity estimates along the edge of the continental shelf, an array of shore-based high-frequency radars (Fig.~\ref{fig:MABSWOT_map}, magenta) measured surface currents over the shelf and upper continental slope. A mooring with a near-bottom SeaBird SBE 37-SMP CTD and an upward-looking 150-kHz ADCP was deployed along the shelf break at a water depth of 303~m during the CalVal period.

A U.S. Naval Research Laboratory Twin Otter aircraft also sampled within the crossover on three flights during the final days of the SWOT commissioning phase (20, 23, and 27 March 2023; Fig.~\ref{fig:MABSWOT_map}, green). The aircraft carried two polarimetric cameras to measure currents and waves at horizontal scales of meters, an infrared camera, and an ocean color sensor.

MAB-SWOT CPIES data are available on Zenodo \cite{Wang.Andres.2025.CPIES.data}. MAB-SWOT Spray glider observations are available from http://spraydata.ucsd.edu \cite{Todd.Owens.2016.data,Todd.2024.MABSWOT.data}.

\subsubsection*{A7. St.~Lawrence Estuary / Saguenay Fjord}
This campaign characterized water-surface variability in a macro-tidal estuarine system where tidal ranges reach 7~m. The SWOT fast-sampling orbit intersected the Saguenay Fjord nearly perpendicular to the estuary's main axis, capturing contrasting dynamical regimes in a single overpass. A pre-launch airborne lidar survey in September 2020 measured water-surface elevation, slope, and waves along 2132~km of flight lines under contrasting tides \cite{matte_airborne_2021}. From March 2023, the network grew to 18 pressure transducers (9 permanent and 4 temporary tide gauges, and 5 nearshore stations installed between May and October 2023), 13 GNSS-IR stations, and three directional wave buoys across the Cal/Val and science phases \cite{matte_benchmark_2026,matte_dataset_2026}, complemented by AirSWOT in August 2023 \cite{simard_airswot_2023}, providing one of the most comprehensive estuarine validation datasets for both nadir and swath measurements.

\subsection{Group B: Mediterranean and European coastal}

\subsubsection*{B1. Corsica CalVal}
\begin{figure}[ht]
\centering
\includegraphics[width=0.8\textwidth]{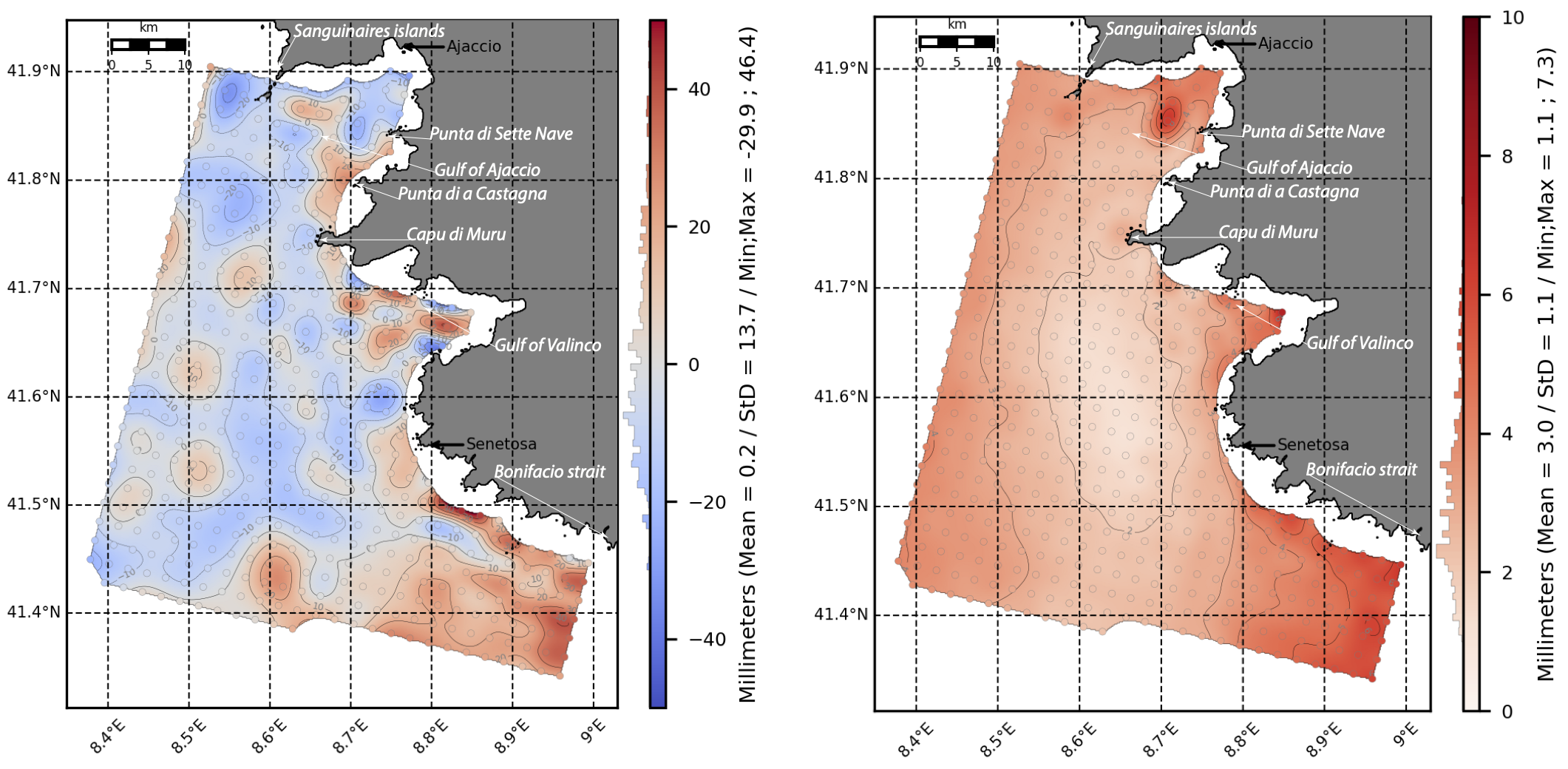}
\caption{Corsica CalVal, KaRIn pass~\#001, Version~D (D0) LR product. Left: mean-centered SWOT SSH bias for cycles 002--055 (August 2023--August 2026), with individual 2-km pixel biases overlaid (colored circles). Right: standard error of the SWOT SSH bias. Figure courtesy of P.~Bonnefond (unpublished data).}
\label{fig:corsica}
\end{figure}

Corsica CalVal extends the Ajaccio/Senetosa absolute calibration site, developed for TOPEX/Poseidon and the Jason series \cite{Bonnefond.Exertier.2021}, with a GNSS-derived reference surface spanning a KaRIn half-swath ($\sim$50~km) \cite{Bonnefond.Laurain.Exertier.Calzas.2026}. The surface unifies historical Ajaccio and Senetosa references (CalNaGeo and Cyclop{\'e}e surveys). Validation against 15 years of nadir altimetry (2010--2025; CryoSat-2, SARAL/AltiKa, Sentinel-3A/B, and Sentinel-6 MF) shows that it is precise to a few millimeters over a wide area; this validation implies a GNSS-surface share of about 4.5~mm, with crossover-adjusted SSH precision near 6.5~mm. Coastal CNES/CLS MSS~2022 differs from the GNSS surface by $\sigma\sim33$~mm (local extrema up to $\pm37$~cm), so coastal MSS alone is insufficient for KaRIn Cal/Val here. An updated analysis (P.~Bonnefond, unpublished data) uses the full reprocessed Version~D (D0) LR product at 2~km for KaRIn pass~\#001 over the first three years of the Science phase (cycles 002--055, August 2023--August 2026). Geographically correlated errors in the GNSS surface are small, most likely below 1~cm (Fig.~\ref{fig:corsica}, left). The mean standard error of the KaRIn SSH bias is 3.0~mm. It is below 2~mm near the basin center and reaches 7.3~mm in some areas (Fig.~\ref{fig:corsica}, right). The standard error is larger in the southeast, where strong currents flow from the Bonifacio Strait; near the swath edge; in the gulfs of Ajaccio and Valinco; and near the coast, where residual land contamination contributes (e.g., Capu di Muru). Most of these areas also have positive mean-centered bias, so a longer record is needed for accurate averaging. For cycles 002--038, SWOT nadir pass~\#542 shows an absolute bias of $-12.1$~mm and $\sigma=23.8$~mm, consistent with Jason/Poseidon lineage at the site.

\subsubsection*{B2. FaSt-SWOT}
FaSt-SWOT (Fine-Scale ocean currents from integrated multi-platform experiments and numerical simulations) was conducted in the Balearic Sea to validate SWOT SSH and to study fine-scale structures (30--100~km) by combining observations, high-resolution models, and machine learning \cite{Pascual2023CruisePlan}. Centered on a SWOT crossover north of Ibiza, it ran in two legs (25--28 April and 7--10 May 2023) from the R/V SOCIB, deploying MVP transects, ADCP, thermosalinograph, two Slocum gliders, and 45 drifters (CARTHE, HEREON, SVP-B), supported by WMOP model runs at 2~km and 650~m \cite{Mourre2024CruiseReport}. The campaign resolved the surface signature of a 20--25-km-radius anticyclonic intrathermocline eddy with a 2--3~cm sea level anomaly and a colder, fresher core between 70 and 450~m \cite{Verger-Miralles.Pascual.2025d0d}, providing a benchmark dataset for SSH and derived currents \cite{Mourre2024Dataset,Pascual2025Dataset}. Shipboard ADCP recorded maximum eddy velocities of 30~cm\,s$^{-1}$ at 155~m, and gliders showed biconvex isopycnals. Compared with conventional altimetry, SWOT improved the eddy's representation by 24\% in sea level (against gliders) and by 35\% and 31\% in horizontal velocity magnitude (against ADCP and drifters) \cite{Verger-Miralles.Pascual.2025d0d}. A follow-on study reconstructs quasi-geostrophic vertical velocity for that western Mediterranean ITE from SWOT SSH and glider density: at 300~m, $|Ro|\sim0.5$ and peripheral $w$ up to $\pm40$~m\,day$^{-1}$, versus $|Ro|\lesssim0.2$ and $w\sim\pm5$~m\,day$^{-1}$ when the same method uses DUACS; curvature-induced frontogenesis organizes the multipolar peripheral upwelling and downwelling \cite{VergerMiralles.Ruiz.Wu.Mahadevan.Mourre.Pascual.2026}. The data for \citeA{Verger-Miralles.Pascual.2025d0d} are archived by \citeA{VergerMiralles.etal.2025.data}, and model simulations of a small mesoscale intrathermocline eddy by \citeA{Mourre.etal.2026.model.data}. The drifter data are archived by \citeA{Demol.2023.drifters.data}.

\subsubsection*{B3. BioSWOT-Med}
\begin{figure}[ht]
    \centering
    \includegraphics[width=0.5\linewidth]{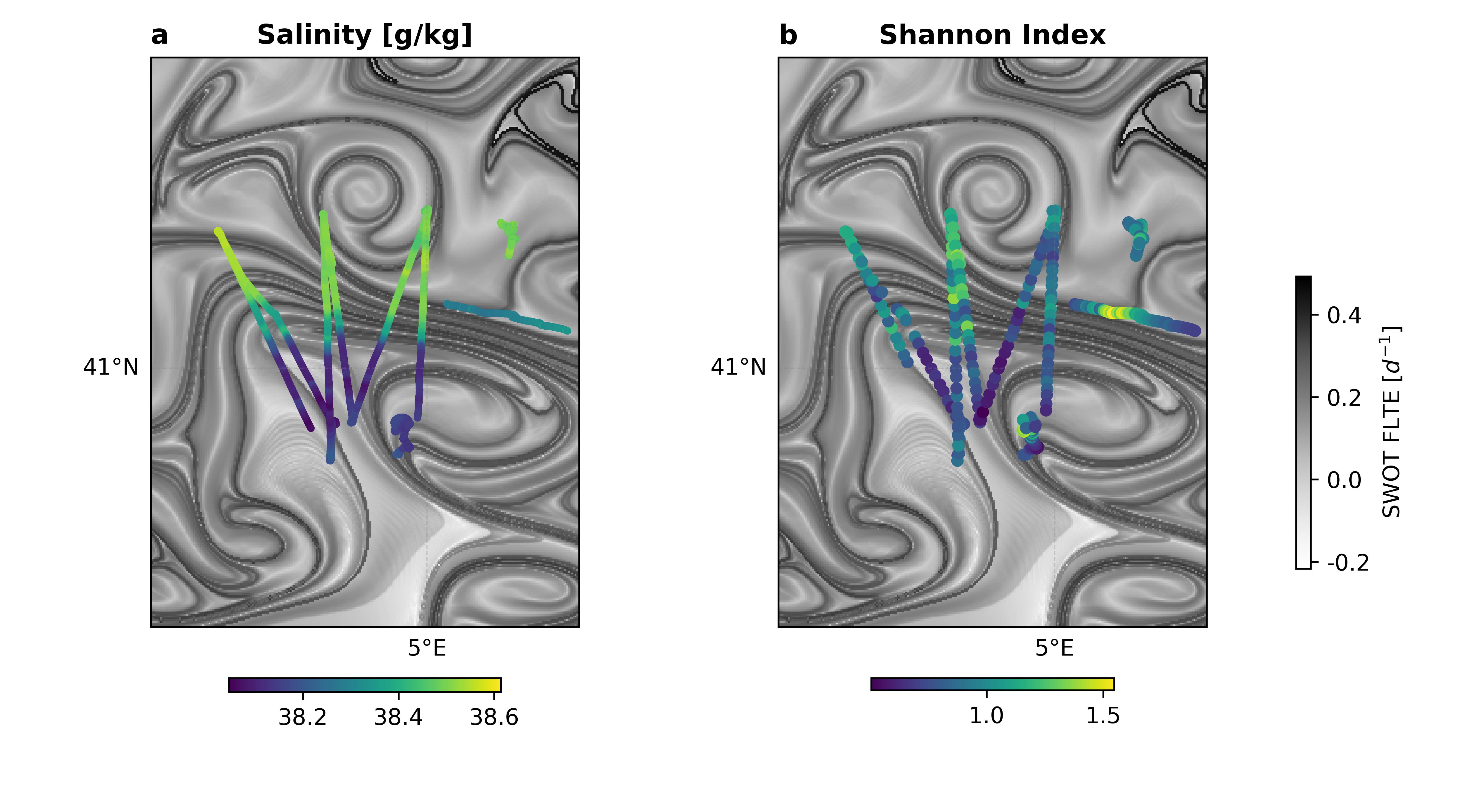}
    \caption{BioSWOT-Med sampled the North Balearic Front under SWOT track~3 in the Western Mediterranean. Surface salinity (a) and the Shannon index from cytometry (b), overlaid on SWOT-derived FTLE on 29 April, show the structuring effect of the dynamics on plankton communities. Courtesy L.\ Oms.}
    \label{fig:bioswot}
\end{figure}

BioSWOT-Med was an interdisciplinary campaign in the Western Mediterranean from 21 April to 15 May 2023 aboard the R/V L'Atalante \cite{DoglioliGregori2023}, timed to the fast-sampling phase to investigate how fine-scale circulation (1--100~km, days to weeks) shapes plankton biodiversity in an oligotrophic, moderate-energy setting. It used an adaptive Lagrangian strategy guided by the SPASSO toolbox \cite{Rousselet2025}, with weekly cycles of horizontal mapping and 24-hour Lagrangian stations across modified Atlantic water (Water mass A), younger Atlantic water (Water mass B), and the North Balearic Front separating them \cite{Millot2005} (Fig.~\ref{fig:bioswot}). The cruise targeted the front under SWOT track~3, with 24-hour Lagrangian stations on 24--28 April, 4--7 May, and 12--13 May \cite{Joel2026}. Instrumentation included a thermosalinograph, hull ADCPs, an underway flow cytometer, 65 drifters, six Argo floats, multiparametric CTD and microstructure profilers, four gliders including a Zooglider, and airborne OSCAR measurements \cite{doglioli2024}. SWOT resolved eddies a few tens of kilometers wide that were invisible to conventional altimetry and captured a sharp frontal meander with a 0.4--0.5 salinity transition and currents above 50~cm\,s$^{-1}$, revealing strong coupling between the dynamics and plankton community structure \cite{Duranson2026,Oms2026,Rolland2026,Joel2026}. These new in~situ observations confirm pre-SWOT results on the impact of fine-scale dynamics on phytoplankton community structure \cite{Tzortzis2021,Tzortzis2023} and open new opportunities to study the drivers of marine biodiversity at global scale by combining in~situ data and satellite remote sensing with advanced statistical analysis \cite{garcia2026}.

\subsubsection*{B4. C-SWOT-2023 / WEMSWOT}
These two joint campaigns described mesoscale and submesoscale variability beneath SWOT in the northern Western Mediterranean during the Cal/Val phase, under the daily SWOT pass between Marseille and Menorca. C-SWOT-2023 used the R/V T\'ethys~II, and WEMSWOT, led by SHOM, used the R/V L'Atalante from 21 March to 18 April 2023. The two ships ran common transects of velocity, temperature, and salinity over the upper 400~m; direct GNSS measurements of sea surface height were tested, and the DRIX uncrewed surface vehicle was trialled for five days \cite{Garreau.2023.CSWOT.cruise}. The experiment sampled currents and hydrography in tandem (2 and 5 nautical-mile separations) with shipboard ADCPs and towed undulating platforms (Seasoar, MVP) and deployed about 40 drifters; the dense drifter releases also supported the momentum-balance reconstruction of \citeA{Demol.Ponte.2026}. The drifter trajectories from C-SWOT-2023, BioSWOT-Med, and FaSt-SWOT (161 drifters deployed in SWOT passes 3 and 16) are archived by \citeA{Demol.2023.drifters.data}.

\subsubsection*{B5. SWOT-UK (Severn Estuary)}
\begin{figure}[ht]
    \centering
    \includegraphics[width=\linewidth]{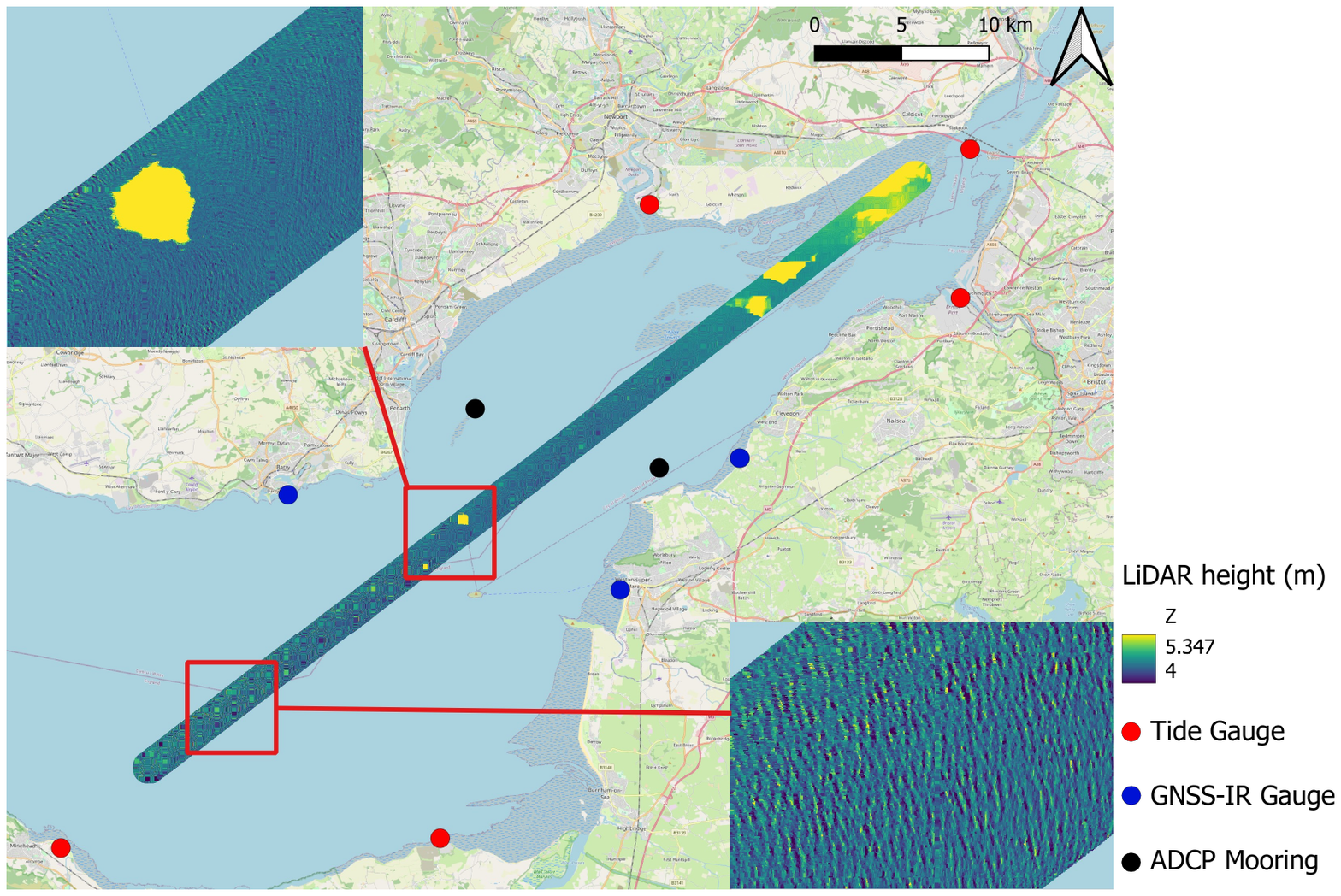}
    \caption{Example data from one of five airborne LiDAR overflights of the River Severn estuary, UK as part of the SWOT-UK project. The collected data form a swath approximately 50km long and 1 km wide down the centre of the estuary and have a spatial resolution of $\sim$1m. Shown are water surface elevations in the British National Grid vertical coordinates which vary from 4 to 5.4m above mean sea level along the estuary. Islands and exposed mudflats show up in yellow and the inset panels show the detail of the wave fields captured by the LiDAR survey, including complex refractions around islands. Also shown are the locations of tide gauges, GNSS-IR gauges and ADCP moorings.}
    \label{fig:swotuk}
\end{figure}

SWOT-UK focused on the hypertidal Severn Estuary, where spring tidal ranges exceed 14~m and extensive intertidal flats and sandbanks fall within the swath. Permanent port tide gauges were augmented with three GNSS-IR water-level gauges (several with wave capability), five airborne lidar surveys at different tidal states, and two seabed-mounted ADCPs with pressure sensors. The lidar surveys comprised two cross-estuary flights on 7 and 25 April 2023 and three along-estuary flights on 16 May, 24 June, and 29 June 2023 \cite{Rong.Bates.2026} (Fig.~\ref{fig:swotuk}). The lidar data are archived by \citeA{Bates.Neal.2026.lidar.data}. For the L3 LR Expert product (v2.0.1, 2-km) on Cal/Val pass~016, data were missing over the study area for 78 of 97 passes because of gaps in the reference surface used in L1B processing. Once corrected, L3 total water levels had RMSDs of 0.059--0.150~m against individual gauges and 0.137~m overall, with a regression slope of 0.99 \cite{Lichtman.Williams.2025}. Ocean products had a standard deviation of difference of 13~cm within 3~km of tide gauges; the high-rate pixel cloud (pass~42) differed from lidar by 37~cm, falling to 14~cm over 100-m grids and 9~cm over 1-km$^2$ areas \cite{Rong.Bates.2026}. Water-level data from the Bristol Channel and Severn Estuary are archived by \citeA{Lichtman.etal.2024.waterlevel.data}.

\subsubsection*{B6. SWOT4COST (English Channel)}
Building on the Severn observations under pass~16, the analysis was extended to the English Channel under consistent acquisition conditions. During the fast-sampling phase, multi-scale coastal processes were studied with pressure sensors, video systems, UAVs, GNSS, lidar, and satellite observations, validating SWOT low-resolution products along pass~16. SSH was assessed near Raz Blanchard and the Baie des Veys using video-derived shoreline data and pressure sensors, and SWH against wave buoys \cite{Turki.Frappart.202577}. Using both 1-day Cal/Val and science-orbit data, SSH and SWH agreed with the in~situ data with a maximum standard deviation of 85~cm, and the results remained significant to within about 3--4~km of the coast at 8--12~m depth \cite{Turki.Frappart.202577}.

\subsubsection*{B7. SWOT-ELBE}
In the Elbe estuary, the University of Bonn built an intertidal digital elevation model (DEM) from SWOT data alone and compared SWOT with in~situ and modeled water levels. The campaign used SWOT pixel-cloud data from July 2023 to November 2025, eight tide gauges, GNSS(R) water-level data, and the local hydrodynamic model GBELBE. Water was separated from exposed tidal flats by adaptive thresholding of the KaRIn backscatter coefficient ($\sigma_0$), refined with a prior water-probability index. After outliers were removed by density-based spatial clustering, a 25-m DEM was generated. The DEM was compared with along-track ICESat-2 data and with the DGM-W~2022 digital terrain model, built from in~situ lidar and multibeam sonar. For the gauge comparison, SWOT pixels within 1~km of each gauge were averaged at each overpass after removing 3$\sigma$ outliers, and the gauge record was interpolated to the overpass time. SWOT water levels were also compared with GBELBE. The SWOT-derived topography of the Elbe estuary is archived by \citeA{Sun.2026.Elbe.topo.data}.

\subsubsection*{B8. CONWEST-DYCO}
CONWEST-DYCO (CIREC-SWOT), conducted by the University of Bonn and the Leibniz Institute for Baltic Sea Research Warnemünde (IOW) within AdAC, ran from 17 to 28 April 2023 in the Gotland Basin, during the SWOT fast-sampling phase, aboard the R/V Elisabeth Mann Borgese. Its purpose was to test whether SWOT could detect small-scale surface dynamics and water-mass distribution in the Central Baltic. It was one of the four annual IOW cruises in the Baltic and is called Circulation and Mesoscale Dynamics of the Eastern Gotland Basin (CIREG) in the IOW reports. Instrumentation included ten ScanFish/ADCP tracks to 140~m, deeper CTD casts, and three permanent moorings (Gotland NE, CE, SW) less than 30~km apart. Steric heights and in~situ velocities were estimated along the ScanFish tracks and compared with SWOT.

\subsection{Group C: equatorial estuaries and the Cape Basin}

\subsubsection*{C1 and E3. Equatorial and tropical estuaries}
A coordinated estuarine effort instrumented the Guayas (Ecuador) and Komo (Gabon) estuaries with networks of water-level gauges (pressure transducers, 20-minute sampling) partially synchronized with the 1-day orbit, supported by RTK-GPS gauge surveys, bathymetric transects, and ADCP measurements of discharge to support hydrodynamic modeling. These macro-tidal, low-latitude systems extend swath-altimetry validation into complex equatorial settings. Detailed data analyses are underway.

\subsubsection*{C2. QUICCHE}
QUICCHE (QUantifying Interocean fluxes in the Cape Cauldron Hotspot of Eddy kinetic energy) was an international experiment in March 2023 at the western edge of the Agulhas Retroflection in the Cape Basin, a global hotspot of eddy kinetic energy and Agulhas leakage. Its purpose was to characterize submesoscale features (10--100~km) generated by mesoscale strain and to estimate heat and salt fluxes. Instrumentation spanned 1--100~km scales: 200 biodegradable CARTHE drifters (109 used for SWOT comparison) drogued at 0.6~m, three gliders including a 62-day Seaglider, a year-long crossover mooring, profiling floats, an X-band radar, three uncrewed surface vehicles, an undulating Wire Flyer CTD, and microstructure profilers. The analysis used 104 cycles of the fast-sampling phase (29 March to 10 July 2023; L3 Expert v2.0.1) along passes 001 and 016, drifter positions every 10~min, and a Seaglider deployed from 22 March to 23 May 2023 from the R/V Revelle. SWOT resolved fronts 28\% sharper than DUACS and captured 15\% more fronts, identified submesoscale cyclones (23--50~km, $R_o>1$) absent from conventional altimetry, and detected jet velocities of 3.3~m\,s$^{-1}$ where DUACS only captured velocities of 1.7~m\,s$^{-1}$ \cite{CoadouChaventon.Swart.2025}. Mooring velocity, temperature, and salinity data from the Cape Basin are archived by \citeA{Sampson.Beal.2026.mooring.data}.

\begin{figure}[ht]
    \centering
    \includegraphics[width=0.95\linewidth]{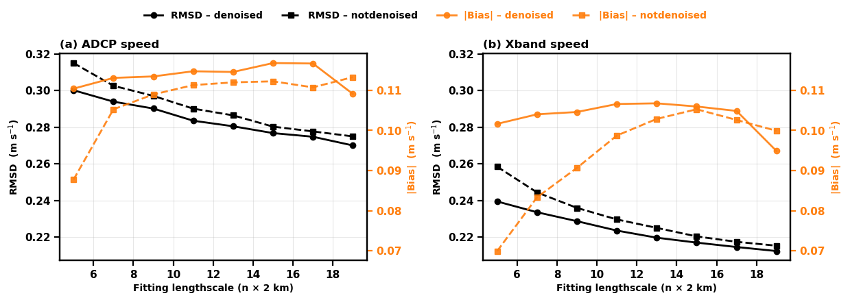}
    \caption{SWOT geostrophic speed compared with (a) ship-mounted ADCP and (b) X-band radar speed during QUICCHE (March 2023), as a function of the SSH fitting length scale ($n\times2$~km). Black lines show RMSD (left axis) and orange lines show absolute bias (right axis); solid lines use denoised SSH and dashed lines use non-denoised SSH. Figure courtesy of A.~N.~Dossa (unpublished data).}
    \label{fig:quicche}
\end{figure}

SWOT geostrophic velocities from the March 2023 QUICCHE observations were also compared with ship-mounted ADCP and X-band radar currents after removal of the Ekman contribution (A.~N.~Dossa, unpublished data; Fig.~\ref{fig:quicche}). Velocities were computed by fitting SSH over length scales of 10--38~km, following \citeA{Tranchant.Phillips.20256k}. A longer fitting length scale lowers the RMSD, from about 0.30--0.31 to 0.27--0.28~m\,s$^{-1}$ against ADCP and from about 0.24--0.26 to 0.21--0.22~m\,s$^{-1}$ against X-band radar. Velocities from denoised SSH have a lower RMSD than those from non-denoised SSH at every length scale. The absolute bias of the denoised product stays near 0.10--0.11~m\,s$^{-1}$, while the non-denoised product has a smaller bias at short length scales, as low as about 0.07~m\,s$^{-1}$ against X-band radar. Denoising improves precision but may also remove part of the velocity signal.

\subsection{Group D: western Pacific, Australian shelves, and Southern Ocean}

\subsubsection*{D1. Northwest Pacific}
\begin{figure}[ht]
    \centering
    \includegraphics[width=0.5\linewidth]{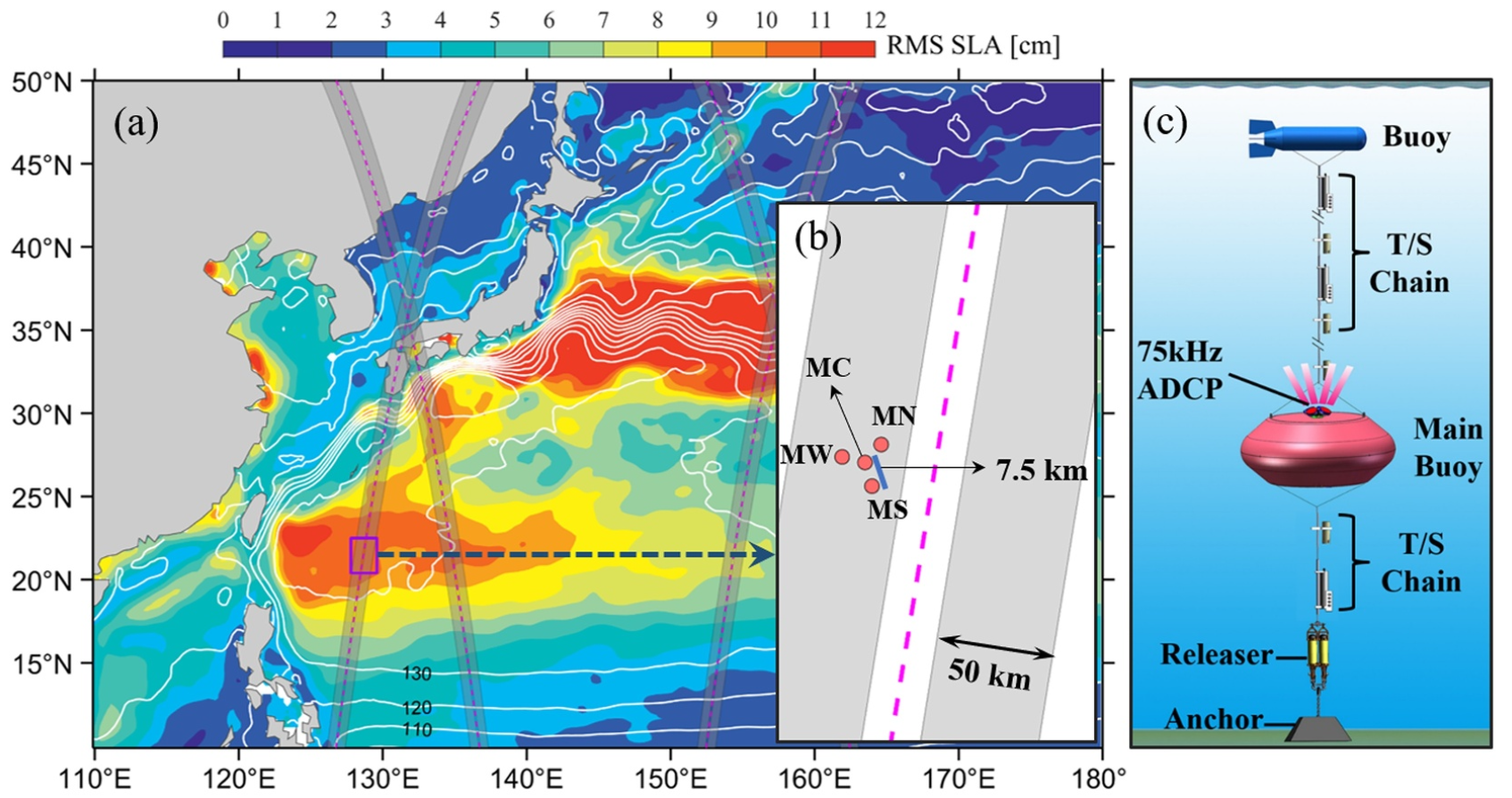}
    \caption{Region and instrumentation of the Northwest Pacific campaign. Reproduced from \citeA{Zhang.Zhao.2024}, CC BY 4.0.}
    \label{fig:nwpacific}
\end{figure}

Conducted by the Ocean University of China within AdAC, this campaign tested whether SWOT could detect balanced submesoscale eddies in the Subtropical Countercurrent, where submesoscale processes coexist with contaminating internal gravity waves (Fig.~\ref{fig:nwpacific}). Four moorings under SWOT pass~021, deployed from the R/V Dongfanghong~3 from 27 July 2022 to 26 June 2023, provided a 90-day overlap with the fast-sampling phase. Moorings MS, MW, and MN formed an equilateral triangle, and MC sat at its center, 7.5~km from each. Each mooring carried an upward-looking 75-kHz ADCP, and MS also carried a T/S chain of 36 temperature loggers and six CTDs. SWOT captured two submesoscale cyclonic eddies in mid-April and mid-May 2023, of equivalent radius 16.0 and 18.8~km and SLA amplitude 2.5 and 2.0~cm, with surface-intensified velocities of 15~cm\,s$^{-1}$ and Rossby numbers near 0.4, demonstrating detection of balanced eddies larger than $\sim$10~km even at moderate signal-to-noise \cite{Zhang.Zhao.2024}. A follow-on SWOT-coordinated survey in the Kuroshio Extension (September 2024; ship, seven gliders, and twenty drifters) provides three-dimensional multi-platform observations of a mesoscale eddy \cite{Du2025KuroshioEddy}.

\subsubsection*{D2. Australian Northwest Shelf (Browse Basin)}
This campaign on the Australian Northwest Shelf (250--400~m depth) targeted a region with large barotropic and baroclinic tides, nonlinear internal waves and submesoscale eddies, with the overall aim of validating algorithms for decomposing SWOT signals in a tidal regime.  Three through-water-column moorings, W310, N280, and S245 (310, 280, and 245~m depth, about 25~km apart), lay under SWOT pass~021 and were in the water from 22 April to 1 June 2023, covering 42 fast-sampling overpasses. The RV Solander was used as a platform to conduct 22 days of spatio-temporal velocity and hydrographic sampling with the vessel ADCP, slocum gliders and drifters.  The moorings measured bottom pressure and full-water-column density, enabling hydrostatic pressure-derived SSHA for comparison with SWOT.  Additionally, each  mooring had through-water-column and near-surface ADCPs  that measured vertical velocity, allowing the non-hydrostatic pressure contribution to SSHA to be estimated for individual nonlinear internal wave events. \citeA{Peng2026sub} compared SWOT L2 LR unsmoothed (250~m) products (version C) from two overpasses. In these examples, the leading wave of a mode-1 and a mode-2 nonlinear internal wave packet was captured well by SWOT, but SWOT smoothed the trailing waves. The mooring data, including computed SSHA contributions from each term, are archived by \citeA{Edge.2026.BrowseBasin.data}.

\subsubsection*{D3. SWOTALIS}
\begin{figure}[ht]
    \centering
    \includegraphics[width=0.5\linewidth]{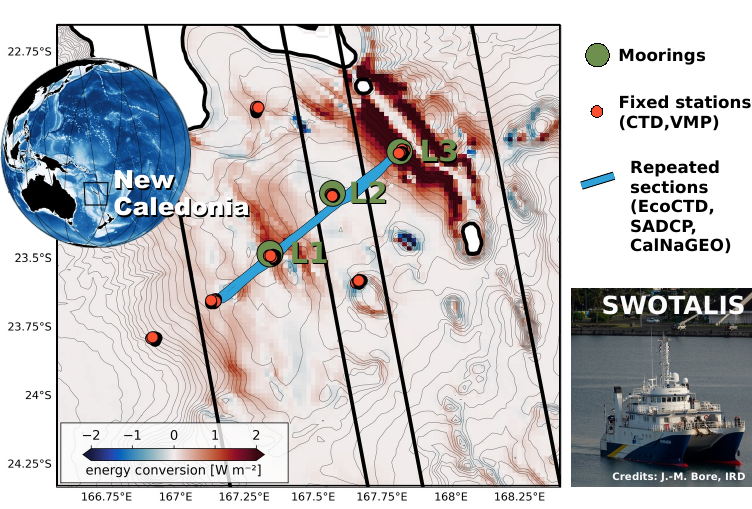}
    \caption{SWOTALIS experiment beneath SWOT swaths south of New Caledonia: moorings L1--L3 (green), fixed CTD/VMP and biogeochemical stations (red), and repeated EcoCTD/SADCP/CalNaGEO sections (blue). Shading shows annual-mean barotropic-to-baroclinic tidal energy conversion \cite{Bendinger2023,Bendinger2025}; the 100-m isobath is the thick black line.}
    \label{fig:swotalis}
\end{figure}

SWOTALIS (SWOT in the Tropics; \shortciteNP{Cravatte.2023.SWOTALIS.cruise}) was a multi-leg experiment south of New Caledonia, within AdAC, designed to resolve the fine-scale vertical structure (1--100~km) over complex bathymetry that generates energetic internal tides, and to disentangle balanced from unbalanced motions in SWOT SSH (Fig.~\ref{fig:swotalis}). Operations aboard the R/V Antéa spanned four legs from March to November 2023: deployment and long fixed stations (Legs~1 and~2), high-resolution spatial sampling along tidal-beam transects with a CalNaGEO geodesic ``carpet'' (Leg~3), and recovery (Leg~4). The cornerstone was an array of three moorings (L1--L3) and a bottom-pressure recorder near L3, deployed from 18 March to 25 November 2023 under SWOT pass~4. L1 and L3 sat at about 600~m depth within the left and right swaths, and L2 sat at about 1,200~m in the nadir gap and was not used for SWOT comparison. The array was supplemented by a Vertical Microstructure Profiler, an underway EcoCTD RapidCast, and hull ADCP, echosounder, and thermosalinograph. SWOT captured roughly three times more SSH variance than nadir altimetry, dominated by semidiurnal internal tides of up to about 10~cm. For the coherent semidiurnal internal tide, the correlation with mooring steric height reached 0.98 at L1 (0.89 for total SSHA). At L3, agreement ($r=0.97$) required adding baroclinic bottom pressure to steric height. HRET22 underestimated the coherent internal-tide amplitude by about 21\% at L1 and 65\% at L3 \cite{Bendinger2026sub}. The mooring data are archived by \citeA{Bendinger.etal.2026.mooring.data}.

\subsubsection*{D4. Bass Strait CalVal}
The Bass Strait altimetry validation facility ($40.6^\circ$S, $145.5^\circ$E) is the only long-term nadir validation site within the SWOT fast-sampling orbit, providing heritage to the launch of TOPEX/Poseidon \cite{White.Coleman.1994}. Its focus for SWOT was the geometric validation of SSH in a coastal shelf-sea environment (30--60~m depth, 6--35~km from shore), with SWH and wet-path delay as secondary variables. Purpose-built instrumentation, developed and trialed before launch \cite{zhou_development_2023}, comprised nine identical GNSS buoys over 80~km (seven along the Sentinel-6 Michael Freilich ground track and two toward the edges of the pass~006 swath, logging at 2~Hz from 2 April to 15 July 2023), three subsurface moorings, three land-based GNSS sites, and a coastal acoustic tide gauge \cite{Hay.Bohe.2025}. Double differences of SWOT and GNSS SSH between buoys gave KaRIn noise of 1.8--7.0~mm (2-km product) and 11.1--13.0~mm (unsmoothed) at 10-km separation, both well below requirement, and SWH agreement to RMSE 0.22~m \cite{Hay.Bohe.2025}. The facility also quantified wet-path-delay variability exceeding the error budget by up to a factor of two below 80~km, and distance-to-coast biases in radiometer wet-troposphere estimates \cite{Hay.Beardsley.2025}. This is one of the instrumental calval sites. More details can be found in their published papers. 

\subsubsection*{D5. FOCUS}
\begin{figure}[ht]
    \centering
    \includegraphics[width=\linewidth]{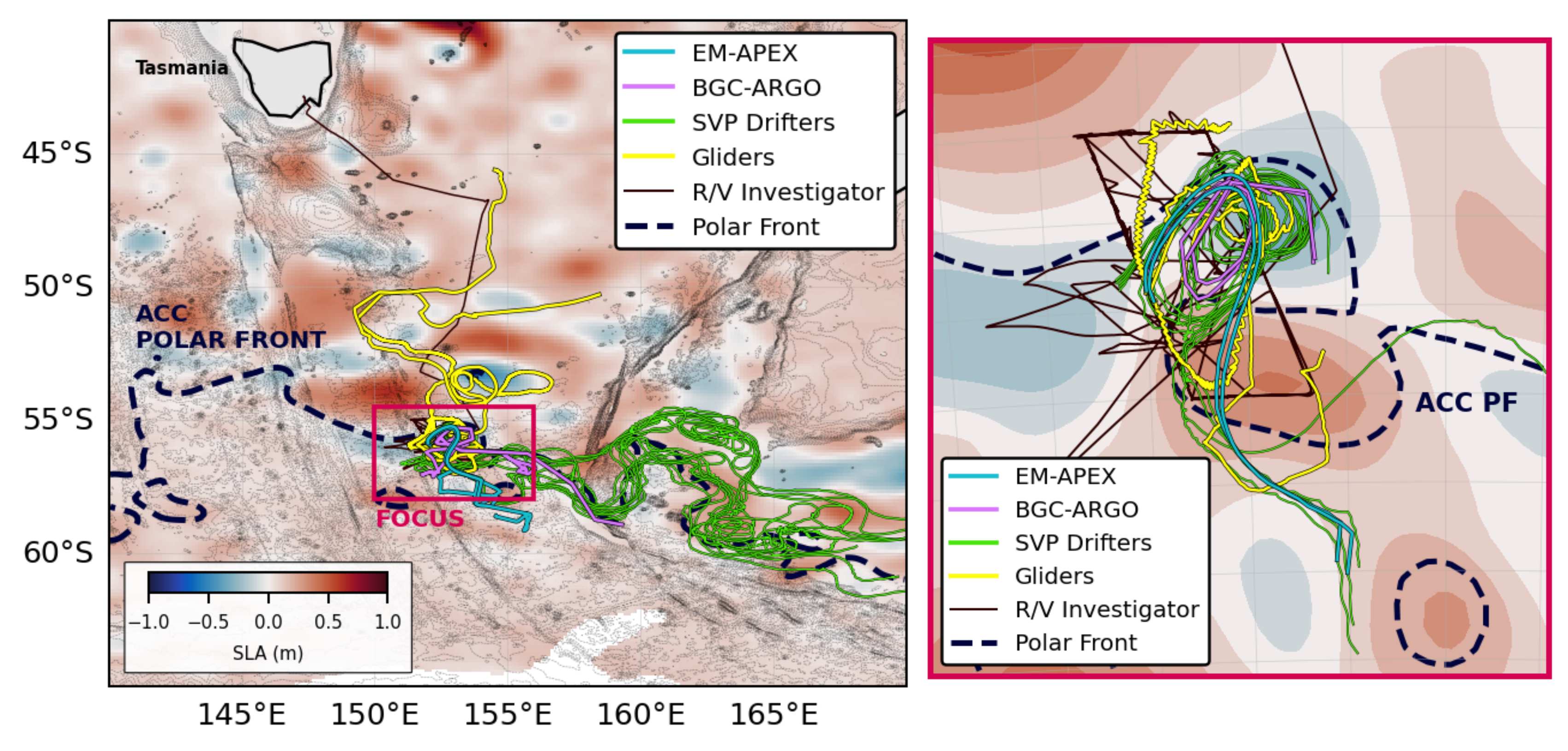}
    \caption{Region of the FOCUS voyage in the ACC, showing trajectories of gliders, BGC-Argo, EM-APEX floats, and surface drifters deployed within an eddy dipole associated with the Polar Front.}
    \label{fig:focus_map}
\end{figure}

FOCUS (Fine-scale Observations of the ACC Under SWOT) was conducted in November--December 2023 within an energetic standing meander of the ACC south of Tasmania, a high-signal-to-noise regime, to determine the scales at which SSH remains a reliable proxy for dynamics and to test geostrophic versus higher-order balances (Fig.~\ref{fig:focus_map}). A Lagrangian release of 12 drifters in pairs from the R/V Investigator tracked a long-lived cyclonic eddy, complemented by 21 drifter trajectories through the meander between July 2023 and April 2024, three gliders, and four floats. Over the science phase (July 2023 to April 2024; product V1.0.2), SWOT geostrophic velocity matched drifters with a regression slope of 0.99 and an RMSD of 9.4~cm\,s$^{-1}$, compared with 0.67 and 12.3~cm\,s$^{-1}$ for DUACS \cite{Tranchant.Phillips.20256k}. SWOT SSH was found to remain predominantly balanced, with geostrophy valid to scales as small as 10~km, optimal filtering scales of 26~km (original SSH) and 18~km (noiseless SSH), a 10--20\% geostrophic bias in high-vorticity cyclonic eddies corrected by cyclogeostrophy, and accurate reproduction of 10--200~km drifter-pair dispersion by virtual particles seeded on SWOT velocity \cite{Tranchant.Phillips.20256k}.

\begin{figure}[ht]
    \centering
    \includegraphics[width=\textwidth]{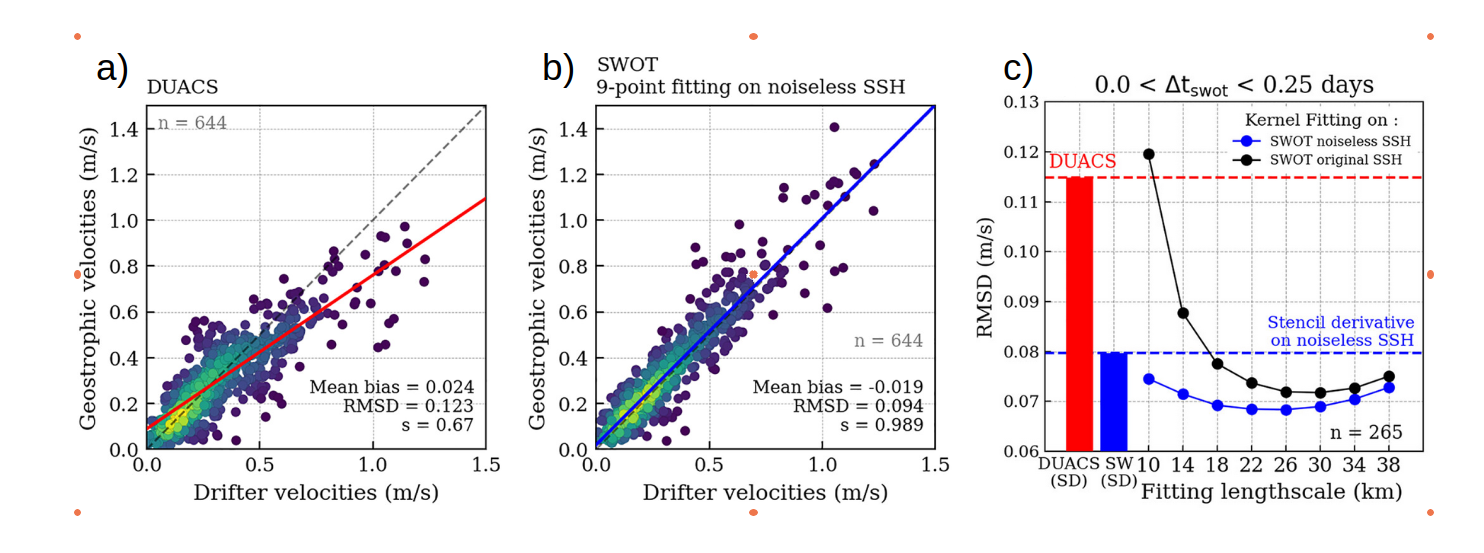}
    \caption{Geostrophic velocity compared with daily-filtered drifters in the ACC. DUACS maps underestimate drifter velocities (a); SWOT improves the agreement (b), with an optimal match near 18--21~km. Reproduced from \citeA{Tranchant.Phillips.20256k}, CC BY 4.0.}
    \label{fig:focus_drifters}
\end{figure}

\subsubsection*{D6. SURVOSTRAL}
\begin{figure}[ht]
    \centering
    \includegraphics[width=\linewidth]{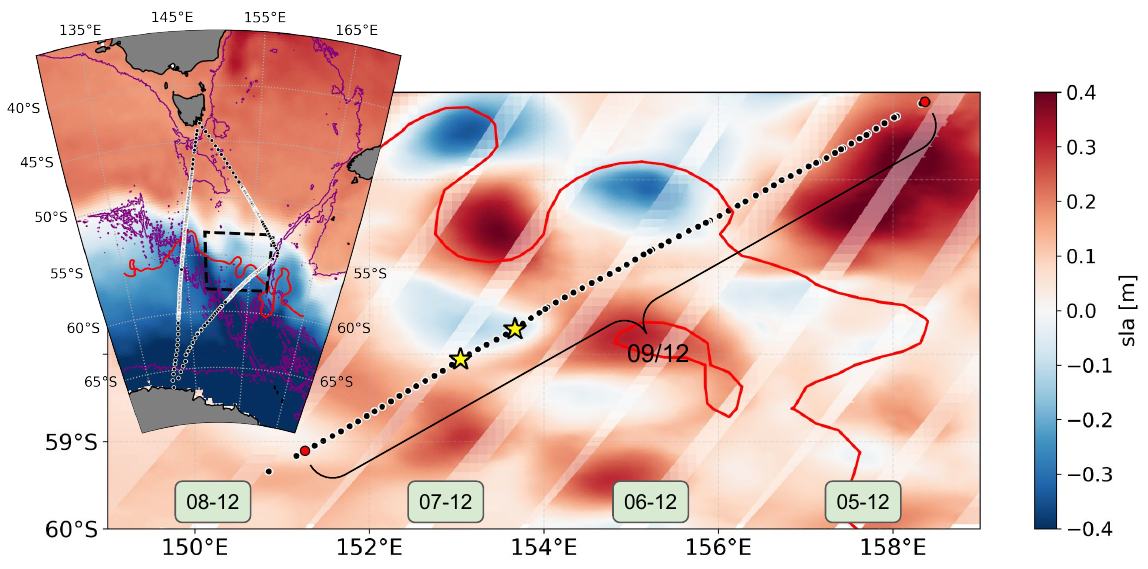}
    \caption{Location and dates of the high-resolution XBT sampling during SURVOSTRAL in December 2023. Reproduced from \citeA{Carli.Vergara.2025vgb}, CC BY 4.0.}
    \label{fig:survostral}
\end{figure}

SURVOSTRAL (Surveillance de l'Océan Austral; \shortciteNP{MorrowGreiner.1992.SURVOSTRAL}) is a long-term monitoring line between Hobart and the French Antarctic base Dumont d'Urville. In December 2023 it conducted intensive high-resolution sampling coincident with SWOT to validate two-dimensional observations of meandering fronts and eddies in the energetic Southern Ocean (Fig.~\ref{fig:survostral}). From the L'Astrolabe, more than 400 XBTs sampled the upper 800~m at very high resolution, reaching every 20~minutes (about every 8~km), along the main ACC branches and under SWOT overpasses, with an underway thermosalinograph identifying the Polar Front. SWOT swaths from 6--8 December and the XBT transect of 9 December agreed in locating the Polar Front, more accurately than gridded products \cite{Carli.Vergara.2025vgb}. An earlier study used SWOT data from the October 2023 science phase, together with a model, to test SWOT-derived surface strain and the reconstruction of vertical velocities and heat fluxes in a deep-reaching cyclonic cold-core eddy via surface quasi-geostrophy \cite{Carli.Vergara.2024f1b}.

\subsection{Group E: South America}

\subsubsection*{E1/E2. Argentine Continental Shelf (PATASWOT and TOSTO)}
Two campaigns over the Argentine Continental Shelf, funded through the CNES-EUMETSAT PATASWOT and TOSTO projects, validated SSHA and SWH in a region of large tidal currents, internal tides, and gravity waves, timed to the 1-day orbit under pass~007. Five in~situ sea-level records sampled the fast-sampling phase along pass~007: the bottom-frame Lander mooring under the track (SBE37 bottom pressure every 10~min from 13 April 2023, and an Aquadopp current profiler over the 89-m water column), a bottom-pressure recorder in the Golfo San Mat\'ias, microwave-radar sensors on the Carina and Vega-Pleyade offshore platforms, and the Puerto Deseado tide gauge. Without tidal and atmospheric corrections, SWOT L3 Expert (v2.0.1) SSH correlated with all stations at $r>0.96$. After these corrections, only the two offshore platforms kept $R^2$ near 75\%, and the result depended on the choice of dynamic atmospheric correction. SWOT geostrophic velocity agreed with the Lander profiler at $r=0.7$ (RMSE 1.0--1.3~cm\,s$^{-1}$), and SWOT captured northward coastally trapped waves with a period of about 4.6 days \cite{CornejoGuzman.Saraceno.2026.preprint}.

\end{document}